\documentclass[acmsmall,nonacm]{acmart}
\usepackage{enumitem}
\usepackage{tikz}
\usepackage{algorithm}
\usepackage{algpseudocode}

\theoremstyle{remark}

\newcommand{\vol}{\operatorname{vol}}
\newcommand{\inj}{\operatorname{inj}}
\newcommand{\dfc}{\operatorname{def}}
\newcommand{\Red}{\mathcal{R}}
\newcommand{\Blue}{\mathcal{B}}
\newcommand{\outflow}{\operatorname{out}}
\newcommand{\inflow}{\operatorname{in}}
\newcommand{\E}{\mathbb{E}}
\newcommand{\htau}{\hat{\tau}}
\newcommand{\sign}{\operatorname{sign}}
\newcommand{\clip}{\operatorname{clip}}
\newcommand{\KL}{\operatorname{KL}}
\newcommand{\Var}{\mathcal{J}}
\newcommand{\Inc}{\mathcal{I}}
\newcommand{\Xnu}{\mathcal{X}_\nu}
\newcommand{\Pot}{\mathcal{Y}}
\newcommand{\Dom}{\mathcal{W}}
\newcommand{\Ub}{\bar U}

\begin{document}

\title{Universally Optimal CONGEST Broadcast}

\author{Grigorii Emdin}
\affiliation{%
  \institution{EPFL}
  \city{Lausanne}
  \country{Switzerland}}

\author{Rachid Guerraoui}
\affiliation{%
  \institution{EPFL}
  \city{Lausanne}
  \country{Switzerland}}

\author{Anton Paramonov}
\affiliation{%
  \institution{ETH Zurich}
  \city{Zurich}
  \country{Switzerland}}
\email{aparamonov@ethz.ch}

\begin{abstract}
We study the broadcast of many packets in the CONGEST model: a source node
holds $k$ packets, and every node of an $n$-node network must receive all of
them. Ghaffari (``Distributed Broadcast Revisited: Towards Universal
Optimality'', ICALP 2015) asked whether a distributed algorithm can solve this
problem optimally on every graph it runs on. We resolve this question by giving
a randomized CONGEST algorithm that, on every graph $G$, finishes in $O(\mathrm{OPT}\cdot \log^3 n)$ rounds with high probability, where $\mathrm{OPT}$ is
the smallest number of rounds in which broadcast on $G$ can be completed.

Our main technique is a distributed subroutine that packs many short paths
with low congestion. It solves a convex optimization problem in a distributed
way, using mirror-prox with Sherman's regularizer.
\end{abstract}


\maketitle

\section{Introduction}\label{sec:intro}

Consider the following problem. In a network $G$ of $n$ nodes, one node, the
source, holds $k$ packets and needs to broadcast them, i.e., every other node must receive all of them. The
nodes do not know the topology of $G$, and in each round each edge carries at
most one packet in each direction. How many rounds are needed?

A straightforward algorithm works as follows. The nodes first build a
breadth-first search tree rooted at the source; this takes
$O(\operatorname{diam}(G))$ rounds, where $\operatorname{diam}(G)$ is the
diameter of $G$, and the tree has depth at most $\operatorname{diam}(G)$. The
source then sends the packets down the tree one after another. Every node
receives the first packet within $O(\operatorname{diam}(G))$ rounds and then
one new packet in every round, so the broadcast finishes in
$O(\operatorname{diam}(G)+k)$ rounds.

Ghaffari~\cite{Gha15}
observed that on some graphs no algorithm is faster: on a path with the source
at one end, the node at the other end receives the last packet only after at
least $\operatorname{diam}(G)+k-1$ rounds. On other graphs, however, broadcast
is much faster. On the complete graph with $k=n-1$ packets, two rounds suffice:
in the first round, the source sends its $i$-th packet to its $i$-th
neighbour, and in the second round, every neighbour of the source sends its
packet to all other nodes. So a good algorithm must adapt its number of rounds
to the topology of $G$; an algorithm that does so on every graph is called
universally optimal (Subsection~\ref{sec:model}).

Despite considerable effort~\cite{Gha15,CCD+24,PW26}, no universally optimal
broadcast algorithm was known. The main obstacle was to find a graph parameter
that characterizes the number of rounds that broadcast needs. Two lower bounds
are straightforward. First, some node is at distance at least
$\operatorname{diam}(G)/2$ from the source, so broadcast needs at least
$\operatorname{diam}(G)/2$ rounds. Second, let the \emph{edge connectivity}
$\mu$ be the smallest number of edges whose removal disconnects $G$. After
removing such $\mu$ edges, some part of $G$ does not contain the source, and
all $k$ packets must enter this part over the $\mu$ removed edges, at most $\mu$
packets per round; so broadcast needs at least $k/\mu$ rounds. Neither lower
bound is tight in general (see, e.g.,~\cite{PW26}). Recently,~\cite{EGP26} found
a polynomially computable parameter, which they call $\tau$, that is tight: every broadcast needs at least $\tau$ rounds, and
an algorithm that knows the whole topology broadcasts within $O(\tau \cdot \log n)$ rounds. This algorithm, however, is centralized. Whether nodes that
do not know the topology can broadcast within a polylogarithmic factor of $\tau$ remained open. We show that they can.

\subsection{Model and problem}\label{sec:model}

\paragraph{Model.} In the CONGEST model~\cite{Pel00}, the network is a connected undirected simple graph $G=(V,E)$ with $n$ nodes. Each node has a unique $O(\log n)$-bit identifier. Computation proceeds in synchronous rounds.
In each round, each edge carries one message of $O(\log n)$ bits in each
direction. Local computation, memory and private randomness are free.
Initially a node knows only its own identifier and its incident edges. It does
\emph{not} know the topology.

\paragraph{Task.} An \emph{instance} $\mathcal{I}$ of broadcast on $G$
consists of a \emph{source} $s\in V$ and $k\ge 1$ \emph{packets}
$p_1,\dots,p_k$, each of $\Theta(\log n)$ bits, where $k = \mathrm{poly}(n)$. Initially only $s$ holds the packets, and every node
must receive all of them.

Notably, a seemingly more general version of the problem, where the $k$ packets are distributed among multiple sources (also known as multiple broadcasts), is no harder than the single-source version: distributing the packets among
several sources at most doubles the completion time~\cite{EGP26}. We hence adhere to the single source for conceptual simplicity.  

\paragraph{Universal optimality.} For a deterministic algorithm $\mathcal{A}$,
let $T_{\mathcal{A}}(G,\mathcal{I})$ be the number of rounds $\mathcal{A}$
takes to solve $\mathcal{I}$. For an instance
$\mathcal{I}=(s,p_1,\dots,p_k)$ on $G$, let
\[
  \mathrm{OPT}(G,\mathcal{I})=\min_{\mathcal{A}}\ \max_{p'_1,\dots,p'_k}\
  T_{\mathcal{A}}\bigl(G,(s,p'_1,\dots,p'_k)\bigr),
\]
where $\mathcal{A}$ ranges over the deterministic algorithms that correctly
solve every instance on $G$. Since $\mathcal{A}$ only needs to be correct on
$G$, it can be thought of as knowing $G$.

An algorithm $\mathcal{A}$ is \emph{universally optimal}~\cite{GKP93,Gha15,HWZ21}
if, for every graph $G$ and every instance $\mathcal{I}$ on $G$, it solves
$\mathcal{I}$ within $\widetilde O(\mathrm{OPT}(G,\mathcal{I}))$
rounds, where
$\widetilde O$ hides factors polylogarithmic in $n$. 

The maximum over the packets in the definition of $\mathrm{OPT}$ is essential. Comparing
$\mathcal{A}$ on $\mathcal{I}$ with the best algorithm for $\mathcal{I}$ alone
would instead give \emph{instance optimality}, which is unattainable: an
algorithm that knows the packets in advance only has to check that the source
holds them, which takes $O(\operatorname{diam}(G))$ rounds~\cite{HWZ21}.

\subsection{Our contribution}

Our main result is a universally optimal algorithm for broadcast in CONGEST.

\newcommand{\mainresulttext}{%
There is a randomized CONGEST algorithm that, on every graph $G$ and every
instance $\mathcal{I}$ on $G$, always completes the broadcast; it does so
within $O(\mathrm{OPT}(G,\mathcal{I})\log^3 n)$ rounds with high probability,
and within $O((\operatorname{diam}(G)+k)\log^3 n)$ rounds in the worst case.}

\begin{theorem}[Main result]\label{thm:main}
\mainresulttext
\end{theorem}

This closes a decade-old open problem \cite{Gha15}.

We used OpenAI's GPT-6.3 Astra to formalize the proof of Theorem~\ref{thm:main} in Lean~4, and Lean checks
it in full, from Lean's standard axioms only. The
formalization is available at
\url{https://github.com/werty144/CONGEST_Broadcast_LEAN}.

\section{Related work}\label{sec:related}
\paragraph*{Shallow tree packing.} A \emph{tree packing} of $G$ is a collection
of spanning trees of $G$. Its \emph{size} is the number of trees, its
\emph{depth} is the largest depth of a tree rooted at $s$, and its
\emph{congestion} is the largest number of trees that share an edge. Splitting
the packets evenly among the trees and sending the packets of each tree down
that tree one after another broadcasts in
$O\bigl((k/\text{size}+\text{depth})\cdot\text{congestion}\bigr)$ rounds.
Conversely, consider a broadcast that finishes in $\mathrm{OPT}(G,\mathcal{I})$ rounds.
For each packet, the edges over which the nodes first receive it form a
spanning tree of depth at most $\mathrm{OPT}(G,\mathcal{I})$. 
An edge carries at most two
packets per round, so these $k$ trees have congestion at most
$2 \cdot\mathrm{OPT}(G,\mathcal{I})$. Keeping each tree independently with probability
$\Theta(\log n/\mathrm{OPT}(G,\mathcal{I}))$ gives, w.h.p., a tree packing of size
$\Theta(k\log n/\mathrm{OPT}(G,\mathcal{I}))$, depth at most $\mathrm{OPT}(G,\mathcal{I})$ and
congestion $O(\log n)$; if $k<\mathrm{OPT}(G,\mathcal{I})$, a single BFS tree suffices.
So, up to a factor $O(\log n)$, $\mathrm{OPT}(G,\mathcal{I})$ is the smallest value of
$(k/\text{size}+\text{depth})\cdot\text{congestion}$ over all tree packings of
$G$~\cite{Gha15}, and broadcasting amounts to building a good tree packing.

Classical tree packings ignore depth. Tutte~\cite{Tut61} and
Nash-Williams~\cite{NW61} showed that a graph of edge connectivity $\mu$ has
$\lfloor\mu/2\rfloor$ edge-disjoint spanning trees. Censor-Hillel, Ghaffari and
Kuhn~\cite{CGK14} compute in $\widetilde O(\operatorname{diam}(G)+\sqrt{n\mu})$
CONGEST rounds weighted spanning trees of total weight $\lceil(\mu-1)/2\rceil$
in which the trees on every edge have total weight at most~$1$. In both, a tree
may have depth $\Theta(n)$ even when $\operatorname{diam}(G)$ is small. Edge
connectivity and diameter alone cannot guarantee small depth: Ghaffari and
Kuhn~\cite{GK13} give a graph of edge connectivity $\mu$ and diameter
$\Theta(\log n)$ in which, for every partition of the edges into spanning
subgraphs, all but $O(\log n)$ of the subgraphs have depth $\Omega(n/\mu)$.
Chuzhoy, Parter and Tan~\cite{CPT20} pack $\lfloor\mu/2\rfloor$ spanning trees
with congestion $2$ and depth
$O\bigl((101\mu\ln n)^{\operatorname{diam}(G)}\bigr)$, and show that this
depth is nearly the best possible. They also show that if every two nodes are
joined by edge-disjoint paths of length at most $\ell$, then a centralized
polynomial-time algorithm finds equally many spanning trees of depth
$O(\ell\log n)$ with congestion $O(\log n)$; our analysis uses a lemma from
this construction~\cite[Lemma~6.6]{CPT20} to prove Lemma~\ref{lem:exist intuit}.
In CONGEST,
Ghaffari~\cite{Gha15}, Chandra et al.~\cite{CCD+24} and Paramonov and
Wattenhofer~\cite{PW26} build tree packings to broadcast; we discuss them
below.

Our algorithm also builds a tree packing, of size $\Omega(k/\tau)$, depth
$O(\tau\log n)$ and congestion $O(\log^2 n)$, in $\widetilde O(\tau)$ rounds.
Up to a factor $O(\log n)$ in the congestion, these are the parameters of the
tree packing of~\cite{Gha15}, obtained without its
$\widetilde O(\operatorname{diam}(G)+k)$ rounds of precomputation.
Chandra et al.~\cite{CCD+24} obtain the parameters of~\cite{Gha15} in
$O(\mathrm{OPT}(G,\mathcal{I})\log n)$ rounds only when $k=\Omega(n)$.

\paragraph*{Prior work.} Ghaffari~\cite{Gha15} was the first to study universally optimal broadcast of
many packets in CONGEST. The algorithm of~\cite{Gha15} first builds a tree
packing using multiplicative weights, and then broadcasts along it, splitting the packets evenly
among the trees and sending the packets of each tree along it one after
another. Unfortunately, building the tree packing takes
$\widetilde\Omega(\operatorname{diam}(G)+k)$ rounds, as many as the naive broadcast along a breadth-first search tree, so~\cite{Gha15} is faster only when many broadcasts reuse one tree packing.

Chandra, Chang, Dory, Ghaffari and Leitersdorf~\cite{CCD+24} broadcast in
graphs of large edge connectivity $\mu$. Their algorithm builds a tree packing
and broadcasts in $\widetilde O((n+k)/\mu)$ rounds. By the lower bound $k/\mu$,
the algorithm is optimal up to polylogarithmic factors when $k=\Omega(n)$. When $\mu$ and $k$ are small
compared to $n$, however, it can be slower than $\mathrm{OPT}(G,\mathcal{I})$ by a factor
of $\widetilde\Omega(n)$.

A recent paper by Paramonov and Wattenhofer~\cite{PW26} studies the problem on expander graphs. Recall that the \emph{mixing time} $t_{\mathrm{mix}}$ of $G$ is the number of steps after
which a lazy random walk on $G$, from any starting node, has a distribution
within inverse-polynomial distance of its stationary distribution, and that expander graphs are graphs with polylogarithmic mixing time. Taking mixing time as a parameter, \cite{PW26} gives an algorithm that completes a broadcast in
$O(\log^3 n\cdot t_{\mathrm{mix}}\cdot\mathrm{OPT}(G,\mathcal{I}))$ rounds with
probability $1-n^{-\Omega(1)}$, so on expanders their algorithm is universally
optimal up to polylogarithmic factors. Its core is a distributed construction,
from many coalescing-branching random walks~\cite{CRR16} run in parallel, of a
tree packing of size equal to the minimum degree, diameter $O(\log n)$ and
congestion $O(\log n)$ on the random graph $G(n,p)$, in which every edge is
present independently with probability $p=\Omega(\log n/n)$. The present
paper removes the factor $t_{\mathrm{mix}}$ and is universally optimal on every graph.

\paragraph*{Routing.} In the routing problem, every packet has its own
destination instead of being needed by every node. Routing has been studied
intensively for throughput: the packets are sent along paths, and the goal is
to minimize the congestion of the paths, for example via multicommodity
flows~\cite{LR99,GK07} or oblivious routing~\cite{Rae08}. Throughput does not
determine the completion time, which also depends on the length of the paths.
Given paths, an algorithm that knows the topology delivers the packets in
$O(\text{congestion}+\text{length})$ rounds~\cite{LMR94}, where length is the
largest length of a path, and delaying every packet by a random number of
rounds achieves $O\bigl((\text{congestion}+\text{length})\log n\bigr)$ rounds
in CONGEST. Ghaffari, Haeupler and Zuzic~\cite{GHZ21} show that oblivious
paths can be within a polylogarithmic factor of the best
$\text{congestion}+\text{length}$.

Distributed algorithms that bound the completion time restrict the instance:
every node $v$ is the source and the destination of at most $\deg(v)$
packets. Under this restriction, packets can be delivered on expanders in
$t_{\mathrm{mix}}\cdot2^{O(\sqrt{\log n\log\log n})}$ rounds~\cite{GKS17} and
$t_{\mathrm{mix}}\cdot2^{O(\sqrt{\log n})}$ rounds~\cite{GL18}, and
deterministically with a similar subpolynomial overhead~\cite{CS20}. On
general graphs, Haeupler, R\"acke and Ghaffari~\cite{HRG22} deliver packets in
$\mathrm{poly}(\operatorname{diam}(G))\cdot n^{o(1)}$ rounds. These bounds lose
super-polylogarithmic factors, whereas our algorithm loses $O(\log^3 n)$.

\paragraph*{Convex optimization for flows.} Our algorithm computes many short
paths with low congestion, a length-constrained flow problem, by convex
optimization. Haeupler, Hershkowitz and Saranurak~\cite{HHS23} give the first
efficient CONGEST algorithms for length-constrained flows: for paths of length
at most $h$, they solve the linear program of length-constrained flows with
multiplicative weights in the style of Garg and K\"onemann~\cite{GK07}, using
a blocking flow along nearly lightest paths in every iteration. For a constant
approximation factor, this takes $\widetilde O(h^{17})$ rounds, and they leave
reducing the dependence on $h$ to $O(h)$ as an open problem. We only need a
relaxation, in which flow need not be conserved at nodes
(Subsection~\ref{sec:relax}), and we solve it with mirror-prox and Sherman's
regularizer in $O(h\log^2 n)=\widetilde O(h)$ rounds (Lemma~\ref{lem:localpf}).

Convex optimization methods for global flow problems have also been brought to
CONGEST: gradient descent with a congestion approximator for maximum
flow~\cite{GKK+18}, first-order methods for transshipment and shortest
paths~\cite{BFKL21,ZGY+22,RGH+22}, and interior-point methods with Laplacian
solvers for maximum flow and minimum-cost flow~\cite{FGL+21,ALH+23,dV23}. On
some graphs, approximating these problems requires
$\widetilde\Omega(\sqrt n+\operatorname{diam}(G))$ rounds~\cite{DHK+12}.
Our algorithm avoids this lower bound: our objective penalizes long paths instead of forbidding them, so every node
only needs information from nodes within distance $\widetilde O(h)$, and our
number of rounds does not depend on $\sqrt n$.

\section{Techniques Overview}
We give an intuitive overview of the algorithm and its analysis.
Appendix~\ref{app:main-result} contains the complete algorithm and proof of
Theorem~\ref{thm:main}; Appendix~\ref{app:convex} proves the optimization results.
\subsection{Universal Optimality through Exponential Guessing}\label{sec:guess-intuit}
Universal optimality sets the ambitious goal of solving every instance
$(G, \mathcal I)$ in about $OPT(G, \mathcal I)$ rounds, up to polylogarithmic
factors, although the nodes do not know $OPT(G, \mathcal I)$. Instead of
$OPT(G,\mathcal I)$, we work with the parameter $\tau$ of~\cite{EGP26}, which
satisfies $\tau=O(OPT(G,\mathcal I))$ by~\cite[Theorem~1]{EGP26},
so it suffices to broadcast in $\widetilde O(\tau)$
rounds. To achieve this, we use the standard technique of
exponential guessing: the nodes try the guesses $\htau=1,2,4,8,\dots$ for
$\tau$, and for each guess they run a subroutine $\texttt{TryBroadcast}(\htau)$
that tries to broadcast in $\widetilde O(\htau)$ rounds.

The subroutine needs two properties. If $\htau\ge\tau$, it succeeds w.h.p.
Otherwise, it either succeeds, 
or the nodes learn that it failed and move on
to the next guess. The number of guesses is small: a broadcast in $O(\operatorname{diam}(G)+k)$ rounds is always possible,
by pipelining the packets along a BFS tree, so
$\tau$ is $O(\operatorname{diam}(G)+k)$, and for $k$ polynomial in $n$, the guess reaches $\tau$ after $O(\log n)$ guesses. Hence the total number of rounds is at most $O(\log n)$ times the cost of the subroutine at the largest guess.

From now on, we fix a guess $\htau$ and describe $\texttt{TryBroadcast}(\htau)$.

\subsection{Broadcasting Structure}\label{sec:structure}
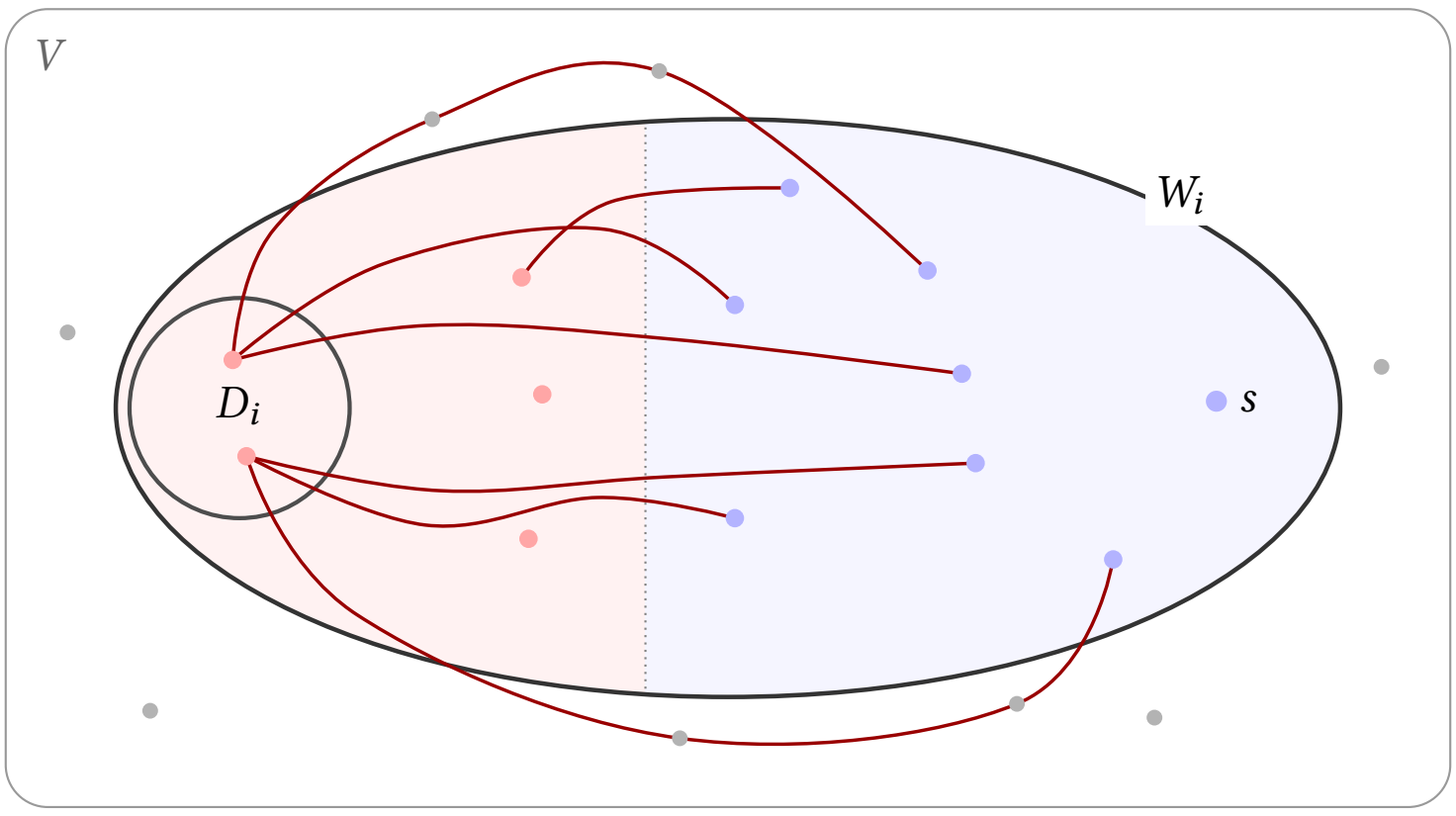
\begin{figure}[ht]
\centering
\begin{tikzpicture}[
    x=0.92cm, y=0.92cm,
    every node/.style={inner sep=1.5pt, font=\small},
    grey node/.style={circle, fill=black!30, inner sep=0pt, minimum size=3pt},
    red node/.style={circle, fill=red!35, inner sep=0pt, minimum size=3.5pt},
    blue node/.style={circle, fill=blue!30, inner sep=0pt, minimum size=3.5pt},
    path line/.style={draw=red!60!black, line width=0.65pt},
    set label/.style={fill=white, inner sep=2pt},
  ]
  \draw[black!40, rounded corners=8pt]
    (-4.55,-2.9) rectangle (5.95,2.9);
  \node[anchor=north west, black!60] at (-4.4,2.75) {$V$};

  \begin{scope}
    \clip (0.7,0) ellipse (4.45 and 2.1);
    \fill[red!5] (-4,-2.2) rectangle (0.1,2.2);
    \fill[blue!4] (0.1,-2.2) rectangle (5.2,2.2);
    \draw[black!50, densely dotted] (0.1,-2.2) -- (0.1,2.2);
  \end{scope}
  \draw[black!80, line width=0.85pt]
    (0.7,0) ellipse (4.45 and 2.1);

  \draw[black!70, line width=0.8pt]
    (-2.85,0) circle (0.8);

  \draw[path line] plot[smooth, tension=0.65] coordinates
    {(-2.9,0.35) (-2.6,1.3) (-1.45,2.1) (0.2,2.45) (2.15,1.0)};
  \draw[path line] plot[smooth, tension=0.65] coordinates
    {(-2.9,0.35) (-1.8,1.05) (-0.2,1.3) (0.75,0.75)};
  \draw[path line] plot[smooth, tension=0.65] coordinates
    {(-2.9,0.35) (-1.5,0.6) (0.3,0.5) (2.4,0.25)};
  \draw[path line] plot[smooth, tension=0.65] coordinates
    {(-2.8,-0.35) (-2.0,-1.5) (0.35,-2.4) (2.8,-2.15) (3.5,-1.1)};
  \draw[path line] plot[smooth, tension=0.65] coordinates
    {(-2.8,-0.35) (-1.5,-0.85) (-0.25,-0.65) (0.75,-0.8)};
  \draw[path line] plot[smooth, tension=0.65] coordinates
    {(-2.8,-0.35) (-1.4,-0.6) (0.25,-0.5) (2.5,-0.4)};

  \draw[path line] plot[smooth, tension=0.65] coordinates
    {(-0.8,0.95) (-0.15,1.5) (1.15,1.6)};

  \foreach \p in {(-1.45,2.1),(0.2,2.45),(0.35,-2.4),(2.8,-2.15),
                   (-4.1,0.55),(5.45,0.3),(-3.5,-2.2),(3.8,-2.25)}
    \node[grey node] at \p {};

  \foreach \p in {(-2.9,0.35),(-2.8,-0.35),
                   (-0.8,0.95),(-0.75,-0.95),(-0.65,0.1)}
    \node[red node] at \p {};
  \foreach \p in {(0.75,0.75),(2.15,1.0),(2.4,0.25),
                   (0.75,-0.8),(3.5,-1.1),(2.5,-0.4),(1.15,1.6)}
    \node[blue node] at \p {};
  \node[blue node, minimum size=4pt] at (4.25,0.05) {};
  \node[anchor=west] at (4.36,0.05) {$s$};

  \node[set label] at (4.0,1.55) {$W_i$};
  \node at (-2.85,0.02) {$D_i$};
\end{tikzpicture}
\caption{Shrinking $W_i$ to $W_{i+1}=W_i\setminus D_i$.
The nodes of $D_i$ obtain many paths to blue nodes; other red nodes
obtain few or none. Grey nodes lie in $V\setminus W_i$ and may
serve as intermediate nodes of paths.}
\label{fig:hierarchy}
\end{figure}

\paragraph*{Nested hierarchy.} We build a nested hierarchy of sets of nodes
\[
  V=W_0\supset W_1\supset\dots\supset W_\Phi=\{s\},
\]
with $\Phi=O(\log n)$. Let $D_i=W_i\setminus W_{i+1}$ be the set of nodes
removed when going from $W_i$ to $W_{i+1}$. Given $W_i$, we choose $D_i$ as
follows. The source $s$ is coloured blue, and every other node of $W_i$ is
coloured red or blue, with probability $1/2$ each. Every red node tries to
establish many paths to blue nodes. The paths must be short and have low
\emph{congestion}, the largest number of paths that share an edge. So not
every red node succeeds; the red nodes that succeed form $D_i$ 
(Figure~\ref{fig:hierarchy}).
We later show that if $\htau\ge\tau$, then each phase removes a constant fraction of $W_i\setminus\{s\}$ in expectation, so after $O(\log n)$ phases only $s$ remains w.h.p.

\paragraph*{Inductive broadcast along the hierarchy.} Once the hierarchy and
its paths are built, we broadcast along the hierarchy in reverse order: first
all nodes of $W_\Phi$ hold all $k$ packets, then all nodes of $W_{\Phi-1}$,
and so on, up to $W_0=V$. The base case $W_\Phi=\{s\}$ holds from the start.
Assume that all nodes of $W_{i+1}$ hold all packets. Since
$W_i=W_{i+1}\cup D_i$, it remains to deliver the packets to the nodes of
$D_i$, and we do so along their short, low-congestion paths between $D_i$ and $W_{i+1}$.

\paragraph*{How good the paths must be.} What do ``many'', ``short'' and
``low congestion'' mean in numbers? We aim at a broadcast in
$\widetilde O(\htau)$ rounds in total, so every node $v\in D_i$ must receive
all $k$ packets over its paths within $\widetilde O(\htau)$ rounds. First,
the paths must have length $\widetilde O(\htau)$; otherwise not even a single packet
arrives in time. Second, a path delivers at most one packet per round, so
$v$ needs $\widetilde\Omega(k/\htau)$ paths. 
Third, if an edge lies on several paths, only one packet crosses it
per round and the others wait, so congestion slows the broadcast down by up
to the same factor; we allow congestion $\widetilde O(1)$. In summary:

\begin{lemma}[Broadcast along paths]\label{lem:alongpaths}
Let $D$ and $W$ be sets of nodes such that every node of $W$ holds all $k$
packets. Assume that there is a collection $\mathcal P$ of paths such that:
\begin{itemize}[nosep]
  \item every path of $\mathcal P$ connects a node of $D$ to a node of $W$;
  \item every path of $\mathcal P$ has length $\widetilde O(\htau)$;
  \item the congestion of $\mathcal P$ is $\widetilde O(1)$;
  \item every node of $D$ is an endpoint of $\widetilde\Omega(k/\htau)$ paths of $\mathcal P$.
\end{itemize}
Then all nodes of $D$ can receive all $k$ packets in $\widetilde O(\htau)$
rounds.
\end{lemma}

The idea is as follows (Lemma~\ref{lem:main-dissemination} in
Appendix~\ref{app:main-result} gives the proof). Every node $v\in D$ numbers its $S_v$ paths $1,\dots,S_v$ and sends
$j$ and $S_v$ along its $j$-th path. The node of $W$ at the other end of this
path then sends to $v$ along it, one after another, the packets whose indices
are congruent to $j$ modulo $S_v$. So every packet reaches $v$ along exactly
one path, and every path carries at most $\lceil k/S_v\rceil=\widetilde
O(\htau)$ packets. Rounds are grouped into \emph{superrounds}, in which every
path may send one packet over each of its edges; since the congestion is
$\widetilde O(1)$, a superround takes $\widetilde O(1)$ rounds. In every
superround, every packet moves one edge further along its path, so the last
packet of a path arrives after at most (length of the path) $+$ (number of
its packets) $=\widetilde O(\htau)$ superrounds.

\paragraph{Why do such paths exist?}
Building these paths is the hardest part. Before asking how to build them,
we ask why they exist at all. The answer follows from the analysis of~\cite{EGP26}, which studies broadcast when the topology is known. We derive the following statement from it in Appendix~\ref{app:exist}:

\begin{lemma}[Existence of short paths; Appendix~\ref{app:exist}]\label{lem:exist intuit}
Assume $\htau\ge\tau$. Then for every $W\subseteq V$ containing $s$,
there is a multiset $\mathcal P$ of simple paths with distinct endpoints
in $W$ such that:
\begin{itemize}[nosep]
  \item every node of $W\setminus\{s\}$ is an endpoint of at least
        $\lceil k/\htau\rceil$ paths of $\mathcal P$;
  \item every path of $\mathcal P$ has length at most $4\htau$;
  \item the congestion of $\mathcal P$ is at most $4$.
\end{itemize}
\end{lemma}

In essence, the lemma says that if a fast broadcast is possible, then there
are many short paths with low congestion. These paths connect arbitrary nodes of $W$, whereas Lemma~\ref{lem:alongpaths} needs paths from red nodes to blue nodes. The colouring bridges this gap: for a non-source endpoint of a path,
the probability that it is red and the other endpoint is blue is at least
$1/4$. Thus, in expectation, a constant fraction of the paths at every node lead from a red node to a blue node.
We can then take $D$ in Lemma~\ref{lem:alongpaths} to be the set of red nodes for which we construct $\Omega(k/\htau)$ such paths.

The next question is how to build such paths in the CONGEST model.

\subsection{Relaxing Paths to Pseudoflow}\label{sec:relax}

We now want to construct many short red-to-blue paths with low congestion.
We can view such a collection as a flow from red nodes to blue nodes:
the flow value on each directed edge is the number of paths that use it.
At each red node, the \emph{injection} is the number of paths that start
there. Every path entering a non-blue node also leaves it, so the outgoing
flow equals the incoming flow plus the injection. Paths stop at blue nodes,
which therefore absorb flow.
Thus we look for a large flow from red nodes to blue nodes along short
paths, with bounded flow on each edge.

Computing such a flow exactly is too slow: on some graphs of diameter
$O(\log n)$, even approximating the value of a maximum flow requires
$\widetilde\Omega(\sqrt n)$ rounds~\cite{DHK+12}. The obstruction is that flow
must be conserved at every node other than the red and blue ones. Adding one
unit of injection at a red node therefore forces a unit of flow along a whole
path to a blue node, changing the flow on up to $4\htau$ edges one after
another. Hence a flow cannot be built by local changes.

We therefore relax exact flows to \emph{pseudoflows}: the flow does not have to
be conserved at nodes, and paths are not required to be short. Instead, we
solve an optimization problem that penalizes, rather than forbids, imbalances
at nodes and long paths. Let $H:=4\htau$
be the maximum length of a path in Lemma~\ref{lem:exist intuit}, and let $r:=\lceil k/\htau\rceil$ be the number of paths we aim for at each red node.

Paths go from red nodes to blue nodes, so we work with directed edges. An
\emph{arc} is an edge together with a direction. Every edge gives two arcs, one
in each direction, except that no arc leaves a blue node. A
\emph{pseudoflow} $x=(f,q)$ consists of $m \leq n^2$ variables: 
\begin{itemize}[nosep]
  \item an \emph{arc value} $f_e\in[0,4]$ for every arc $e$, and
  \item an \emph{injection} $q_v\in[0,r]$ for every red node $v$ ($q_v=0$ for
        every other node),
\end{itemize}
with no further constraints. For a non-blue node $v$, let $\outflow(v)$ and
$\inflow(v)$ be the sums of the arc values of the arcs leaving and entering
$v$. The \emph{imbalance} of $v$ is
\[
  d_v \;=\; \outflow(v)-\inflow(v)-q_v .
\]
Three quantities measure a pseudoflow:
\[
  \vol(x)=\sum_{e} f_e \ \ (\text{volume}),\qquad
  \inj(x)=\sum_{v\in\Red} q_v \ \ (\text{injection}),\qquad
  \dfc(x)=\sum_{v\notin\Blue}|d_v| \ \ (\text{defect}) \, ,
\]
where $\Red$ and $\Blue$ are the sets of red and blue nodes, respectively.
We minimize the objective
\begin{equation}\label{eq:F}
  F(x) = \dfc(x)+\frac{\vol(x)}{8H}-\frac{\inj(x)}{2}.
\end{equation}

The objective penalizes the defect, which keeps the pseudoflow close to a
flow: flow that is injected but does not reach a blue node leaves an imbalance
somewhere. It rewards injection, but only along short paths: adding a path of
length $\ell$ from a red node to a blue node changes $F$ by
$\frac{\ell}{8H}-\frac12$, so there is no benefit for a solution to inject paths longer than $4H$.

\subsection{Solving Pseudoflow Through Distributed Convex Optimization}\label{sec:convex}

To see which objective values we aim for, take the paths of
Lemma~\ref{lem:exist intuit} that connect a red node to a blue node, orient them from the red endpoint to the blue one,
and cut them at their first blue node. Keep at most $r$ paths starting
at each red node. If $X$ paths remain, sending one unit along each
gives a feasible pseudoflow with zero defect, length at most $H$ per
path, and congestion at most $4$. Hence
$F\le 0+XH/(8H)-X/2=-3X/8$.

We call this subcollection of paths the \emph{comparator}, $X \in \mathbb{N}$ its value,
and $x^* \in \mathbb{R}_{\geq 0}^m$ its pseudoflow. In particular,
$\|x^*\|_1=\vol(x^*)+\inj(x^*)\le(H+1)X$.
The nodes do not know the comparator, and nothing they compute depends on it. We use $F(x^*)$ as a target for the minimization. We want:

\begin{lemma}[Local pseudoflow]\label{lem:localpf}
In $O(H\log^2n)$ CONGEST rounds, the nodes compute a pseudoflow
$\bar x$ such that, for every comparator with $X\ge1$,
\[
  F(\bar x)\le F(x^*)+\frac X8\le-\frac X4.
\]
\end{lemma}

\paragraph{Gradient descent and why it is too slow.}
The straightforward approach would be to use gradient descent to minimize
the objective function. The lemma asks for
$F(\bar x)\le F(x^*)+X/8$.
After $N$ steps, gradient descent\footnote{Since $F$ contains the absolute
values $|d_v|$, it is not differentiable everywhere. We therefore use
\emph{subgradient descent}: instead of a gradient at $x$, we use a
\emph{subgradient}, a vector $g$ such that
$F(z)\ge F(x)+\langle g,z-x\rangle$ for every feasible $z$.}
with an appropriate step size guarantees
$F(\bar x)-F(x')\le O(\|x'\|_2\sqrt m/\sqrt N)$
for every $x'$~\cite[Theorem~3.2]{Bub15}; in particular, for $x'=x^*$,
the error bound is of order $\|x^*\|_2\sqrt m/\sqrt N$.
This has two problems.
\begin{enumerate}[label=(P\arabic*),nosep]
  \item \emph{Dimension.} The bound grows with the number $m$ of variables,
        including all the variables that are zero in $x^*$.
  \item \emph{Kinks.} Even with the bound $(H+1)X$ on $\|x^*\|_1$ in place
        of $\|x^*\|_2\sqrt m$, the rate $1/\sqrt N$ needs
        $N\approx H^2$ steps to obtain error at most $X/8$, yielding a
        broadcast algorithm in $\widetilde O(\tau^2)$ rounds.
        This rate is unavoidable in the worst case for methods that only
        see subgradients of nonsmooth convex functions~\cite{NY83},
        and $F$ has kinks: the absolute values $|d_v|$.
\end{enumerate}
We replace plain gradient descent by a method based on three ideas. Idea~1
fixes (P2), Idea~2 fixes (P1), and Idea~3 computes every optimization step in few rounds in CONGEST.

\paragraph{Idea 1~\cite{Nes05,Nem04}: replace the kinks by a game.} Since
$|d_v|=\max\{y_vd_v: -1\le y_v\le1\}$, we have $F(x)=\max_yL(x,y)$, where
\[
  L(x,y)\;=\;\sum_{v\notin\Blue}y_v\,d_v+\frac{\vol(x)}{8H}-\frac{\inj(x)}2
\]
and every entry of $y$, the \emph{potential} $y_v$ of node $v$, is between
$-1$ and $1$. We now want to solve $\min_x\max_y L(x,y)$.
This is a game: one player chooses $x$ and wants $L$ small,
the other chooses $y$ and wants $L$ large. $L$ has no kinks; it is
linear in $x$ and linear in $y$. If the nodes compute $\bar x$ and $\bar y$,
then with $y'_v=\sign(d_v(\bar x))$ we have $F(\bar x)=L(\bar x,y')$ and
$F(x')\ge L(x',\bar y)$ for every $x'$, so
\begin{equation}\label{eq:gap}
  F(\bar x)-F(x')\;\le\;L(\bar x,y')-L(x',\bar y).
\end{equation}
For such games there are methods whose error decreases as $1/N$ instead of
$1/\sqrt N$. We use the \emph{mirror-prox} method~\cite{Nem04}. It is
parametrized by a \emph{regularizer} $\varphi$, a convex function of $(x,y)$.
It starts at the point where $\varphi$ is smallest and makes $N$
\emph{iterations}, each consisting of two \emph{steps}. A step computes
a new point $(x,y)$ from the current point and the gradient of $L$, by
solving an optimization problem determined by $\varphi$. The output $(\bar x,\bar y)$
averages the first point computed in each iteration.
We do not solve the optimization problem of a step
exactly, only to some precision, so every step introduces a small error. The
output is an average over the iterations, so these errors do not build up: they
only add their average to the guarantee. By choosing the precision
appropriately, we keep this average below a small constant.

To keep the computation finite-precision, the variables lie in
$\Xnu=\prod_j[\nu,U_j]$, where $\nu=2^{-6}n^{-4}$ and $U_j$ is $4$
for an arc and $r$ for an injection. The small positive floor keeps
logarithms bounded. We compare with $x^\nu_j=\max\{x^*_j,\nu\}$;
Lemma~\ref{lem:phistar-formal} bounds the cost of this change.

\begin{theorem}[Mirror-prox; {\cite{Nem04,CST21}}, Appendix~\ref{app:mp}]\label{thm:mp}
Let $\varphi\ge0$ be a regularizer that is $0$ at the starting point and
such that $L$ is relatively Lipschitz with respect to $\varphi$
(Definition~\ref{def:rl}). If every step is computed accurately
(Definition~\ref{def:acc}), then the output
$\bar x,\bar y$ satisfies, for every $x'\in\Xnu$ and every $y'$ with
$-1\le y'_v\le1$ for all $v$,
\[
  L(\bar x,y')-L(x',\bar y)\;\le\;\frac{\varphi(x',y')}N+0.02 .
\]
\end{theorem}

\noindent In particular, by~\eqref{eq:gap} with $x'=x^\nu$,
$F(\bar x)-F(x^*)\le\varphi(x^\nu,y')/N+0.04$, including the flooring cost.
So we want a regularizer $\varphi$ for which $\varphi(x^\nu,y')$ is small for
every $y'$; ideally, it depends only on the variables that are non-zero in
$x^*$.

\paragraph{Idea 2: a regularizer that charges only the comparator.} We adapt
Sherman's regularizer~\cite{She17} and take
\[
  \varphi(x,y)\;=\;6\sum_{v\notin\Blue}\ \sum_{j\text{ at }v}
       \Bigl(\frac{x_jy_v^2}{2}+16x_j\ln\frac{x_j}{\nu}\Bigr),
\]
where ``$j$ at $v$'' ranges over the arcs with endpoint $v$ and the injection
of $v$. A coordinate that is zero in $x^*$ is set to $\nu$ in $x^\nu$
and contributes only $O(\nu)$. The remaining terms are proportional
to the nonzero coordinates of $x^*$.
This gives the following bound.
\begin{lemma}[Comparator cost; Appendix~\ref{app:reg}]\label{lem:phistar}
$\varphi(x^\nu,y')=O(HX\log n)$ when $X\ge1$, for every $y'$ with $-1\le y'_v\le1$ for all
$v$.
\end{lemma}

\noindent Moreover, $\varphi$ has the property that Theorem~\ref{thm:mp} needs:

\begin{lemma}[Sherman's regularizer; Appendix~\ref{app:reg}]\label{lem:sherman}
  $L$ is relatively Lipschitz with respect to $\varphi$.
\end{lemma}

\paragraph{Idea 3: local steps.} The crucial property of our objective function from the point of view of distributed computation is that it splits linearly into one term
per node, and each node can compute the gradient of its own term in $O(1)$
rounds. To see this, we first fix where the variables are stored: every node $v$ holds the arc values of the arcs leaving $v$, its
injection $q_v$ if $v$ is red, and its potential $y_v$ if $v$ is non-blue.
Then
\[
  L\;=\;\sum_{v\notin\Blue}L_v, \text{ where }\qquad
  L_v\;=\;y_v\bigl(\outflow(v)-\inflow(v)-q_v\bigr)+\frac{\outflow(v)}{8H}-\frac{q_v}2,
\]
and $L_v$ depends only on what $v$ holds and on the arc values of the arcs
entering $v$. Hence every variable appears in at most two of the terms $L_v$:
the arc value of an arc from $v$ to $u$ appears in $L_v$ and in $L_u$, while
$q_v$ and $y_v$ appear only in $L_v$. The entry of the gradient of $L$ for a
variable is therefore the sum of at most two partial derivatives, and the
nodes compute the entries for everything they hold in $2$ rounds:
\begin{enumerate}[nosep]
  \item every node sends the arc value of each arc leaving it to the head of
        that arc;
  \item every node $v$ now knows $\inflow(v)$, computes the partial
        derivatives of $L_v$, and sends the partial derivative with respect
        to the arc value of each arc entering $v$ to the tail of that arc;
  \item every node adds each partial derivative it received to its own
        partial derivative with respect to the same arc value.
\end{enumerate}
The regularizer splits in the same way: $\varphi$ is a sum of one term per
node $v$, which depends only on what $v$ holds and on the arc values of the
arcs entering $v$.

Recall that an optimization step is not computed exactly. The nodes compute the gradient of
$L$ as above, start from a rough approximation of the new point, and improve
its precision by \emph{repetitions}. In a repetition, every node learns what its neighbours
currently hold and updates what it holds by an explicit formula
(Appendix~\ref{app:alt}). Because $L$ and $\varphi$ split into terms of single
nodes, this formula involves only the node and its neighbours, so a
repetition takes $O(1)$ rounds. Every repetition improves the precision by a
constant factor, and the precision we need is inverse polynomial in $n$, so
$O(\log n)$ repetitions suffice. Hence a step takes $O(\log n)$ rounds, and
$N$ iterations of mirror-prox take $O(N\log n)$ rounds.

\begin{lemma}[Local steps; Appendix~\ref{app:alt}]\label{lem:alt}
With Sherman's regularizer, the nodes compute a step accurately in
$O(\log n)$ rounds.
\end{lemma}

\paragraph{Obtaining the pseudoflow.}
Run $N=\lceil2^{17}H\ln n\rceil$ mirror-prox iterations with accurate local
steps, then round the average down to an inverse-polynomial grid.
This final rounding gives an $O(\log n)$-bit encoding for every output
coordinate. Lemma~\ref{lem:main-optimization} proves that the step errors,
comparator flooring, and final rounding together cost at most $X/8$ when
$X\ge1$, establishing Lemma~\ref{lem:localpf}. We use $\bar x$ below for this
rounded output. Since each of the $N=O(H\log n)$ iterations takes $O(\log n)$ rounds (Lemma~\ref{lem:alt}), the round complexity is $O(H\log^2 n)$.

\subsection{From Pseudoflow Back to Paths Through Random Walks}\label{sec:walks-intuit}
We now turn the pseudoflow $\bar x$ of Lemma~\ref{lem:localpf} into paths;
we write $\bar x=(f,q)$. A pseudoflow can violate conservation at a non-blue node
$v$ in two ways: $v$ can send out more than it receives,
$\outflow(v)>\inflow(v)+q_v$, or less, $\outflow(v)<\inflow(v)+q_v$. We find
paths with \emph{tokens} that perform random walks along the arcs, choosing
each arc with probability proportional to its arc value. Tokens handle the
first case by themselves: if few tokens enter $v$, then few tokens leave $v$,
and the excess arc value on the arcs leaving $v$ simply goes unused. For the
second case, we let tokens \emph{die}: a token at $v$ survives with
probability $\outflow(v)/(\inflow(v)+q_v)$, so that in expectation only as
many tokens leave $v$ as the arcs leaving $v$ carry.

\paragraph*{The process.} For a non-blue node $v$, let
$M_v=\max\{\outflow(v),\,\inflow(v)+q_v\}$.
\begin{itemize}[nosep]
    \item Every red node $v$ creates $q_v$ tokens in expectation by performing $r=\lceil k/\htau\rceil$ independent trials, each creating one token with probability $q_v/r$. 
    \item Tokens then make \emph{moves}, all at the same time. In a move, a token at a non-blue node $v$ moves along an arc $(v,u)$ with probability $f_{(v,u)}/M_v$, and dies with the remaining probability $1-\outflow(v)/M_v$.
  \item A token that enters a blue node \emph{succeeds} and stops.
  \item A token that has made $8H$ moves without succeeding or dying is
        \emph{truncated} and discarded.
\end{itemize}
To turn a token that succeeds into a path, we give each token a unique identifier, formed by its starting node's identifier
and a local index, and each node records where it first received the token from,
keeping this record unchanged on revisits. If the token succeeds,
we follow these records backwards to its red starting node. Each record
points to a node visited earlier, so cycles are skipped and the resulting
path is simple (Lemma~\ref{lem:main-sampling}).

\paragraph*{Analysis.} We need to show two things: since $F(\bar x)\le-X/4$
(Lemma~\ref{lem:localpf}, for $X\ge1$), at least $X/2$ tokens succeed in expectation; and
w.h.p.\ the resulting paths have congestion $O(\log n)$.
When $X=0$, the bound $X/2=0$ on the number of successful tokens holds trivially.

For a non-blue node $v$ and $t\ge0$, let $N_t(v)$ be the expected number of
tokens at $v$ after $t$ moves, and let $\bar N_t(v)=N_0(v)+\dots+N_t(v)$ be the
expected number of visits to $v$ in the first $t$ moves; a token that is at
$v$ at several times counts once for each time. We show by induction on $t$
that $\bar N_t(v)\le M_v$ for every non-blue node $v$.
\begin{itemize}
  \item For $t=0$: $\bar N_0(v)=N_0(v)=q_v\le M_v$.
  \item For $t>0$: tokens arrive at $v$ from non-blue nodes $u$ with an arc
        $(u,v)$. In expectation, $N_{t'-1}(u)$ tokens are at $u$ after $t'-1$
        moves, and $N_{t'-1}(u)\cdot f_{(u,v)}/M_u$ of them move to $v$ in
        move $t'$. Hence
        \begin{align*}
          \bar N_t(v) &= q_v+\sum_{1\le t'\le t}\ \sum_{u}N_{t'-1}(u)\,\frac{f_{(u,v)}}{M_u}
                  = q_v+\sum_{u}\frac{f_{(u,v)}}{M_u}\,\bar N_{t-1}(u)\\
                 &\le q_v+\sum_{u}f_{(u,v)} = q_v+\inflow(v)\le M_v,
        \end{align*}
        where the first inequality is the induction hypothesis.
\end{itemize}
This has three consequences.
\begin{itemize}
  \item \emph{Moves along an arc.} The expected number of moves along an arc
        $(u,v)$, over all tokens and all times, is at most
        $\bar N_{8H}(u)\cdot f_{(u,v)}/M_u\le f_{(u,v)}\le4$.
        For an undirected edge, the number of distinct tokens that ever
        traverse it is a sum of independent indicators with total mean
        at most $8$. Chernoff bounds therefore give path congestion
        $O(\log n)$ w.h.p.
  \item \emph{Deaths.} The expected number of tokens that die at $v$ is at most
        \[
          \bar N_{8H}(v)\Bigl(1-\frac{\outflow(v)}{M_v}\Bigr)
          \le M_v-\outflow(v)=\max\{0,\,q_v+\inflow(v)-\outflow(v)\}\le|d_v|.
        \]
        Summing over $v$, the expected number of deaths is at most $\dfc(\bar x)$.
  \item \emph{Truncations.} Every truncated token made $8H$ moves, and by the
        first consequence, the expected total number of moves is at most
        $\sum_e f_e=\vol(\bar x)$. So the expected number of truncated tokens is at
        most $\vol(\bar x)/(8H)$.
\end{itemize}
Every token spawned either succeeds, dies, or is truncated, so the expected number of
tokens that succeed is at least
\[
  \inj(\bar x)-\dfc(\bar x)-\frac{\vol(\bar x)}{8H}\;=\;-F(\bar x)+\frac{\inj(\bar x)}2 .
\]
For $X\ge1$, Lemma~\ref{lem:localpf} gives $-F(\bar x)\ge X/4$, which bounds the first
term. For the second term, we expand the definition~\eqref{eq:F} of $F$:
\[
  \dfc(\bar x)+\frac{\vol(\bar x)}{8H}-\frac{\inj(\bar x)}2
  \;=\;F(\bar x)\;\le\;-\frac X4 ,
\]
so
\[
  \frac{\inj(\bar x)}2\;\ge\;\frac X4+\dfc(\bar x)+\frac{\vol(\bar x)}{8H}
  \;\ge\;\frac X4 ,
\]
where the last inequality holds since the defect and the volume are
nonnegative. Adding the two bounds, the expected number of tokens that succeed
is at least $\frac X4+\frac X4=\frac X2$.

\subsection{Building the Hierarchy}\label{sec:build}
We now have all the pieces to build the hierarchy
$V=W_0\supset W_1\supset\dots\supset W_\Phi=\{s\}$ of
Subsection~\ref{sec:structure}. The nodes run $\Phi=c\log n$ \emph{phases},
numbered $0,1,\dots,\Phi-1$, for a constant $c$ chosen below. Phase $i$
starts with $W_i$ (so $W_0=V$), chooses the set $D_i$ of nodes to remove, and
sets $W_{i+1}=W_i\setminus D_i$ (Figure~\ref{fig:hierarchy}). Phase $i$ does
the following.
\begin{enumerate}[nosep]
  \item Colour $s$ blue and every other node of $W_i$ red or blue, with
        probability $1/2$ each.
  \item Compute a pseudoflow by Lemma~\ref{lem:localpf}.
  \item Run the tokens of Subsection~\ref{sec:walks-intuit} on this
        pseudoflow. Every token that succeeds gives a path from the red node
        where it was created to a blue node.
  \item For a red node $v$, let $S_v$ be the number of paths it got.
        If $S_v\ge r/16$, where $r=\lceil k/\htau \rceil$, then $v$ joins $D_i$ and keeps
        its paths; otherwise its paths are discarded and $v$ stays in $W_{i+1}$.
\end{enumerate}

\paragraph*{The paths are good enough.} Let $v\in D_i$. Each path of $v$ ends
at a node that was blue in phase $i$, and blue nodes are not removed in phase
$i$, so each path of $v$ ends in $W_{i+1}$. Moreover, $v$ has at least $r/16$
paths, each of length at most $8H=O(\htau)$, and w.h.p.\ the paths of a phase
have congestion $O(\log n)$ (Subsection~\ref{sec:walks-intuit}). So the paths
of phase $i$ satisfy Lemma~\ref{lem:alongpaths} with $D=D_i$ and $W=W_{i+1}$,
and the inductive broadcast of Subsection~\ref{sec:structure} works. This
does not need $\htau\ge\tau$; that assumption is needed only to show that
$W_\Phi=\{s\}$.
The congestion bound above holds only w.h.p.; the formal implementation additionally caps the communication and checks the congestion of the paths it keeps,
rejecting a phase if a cap is exceeded. Thus the paths that are kept meet the required bounds on every execution; see
Lemma~\ref{lem:main-sampling}.

\paragraph*{Progress in one ideal phase.} We first ignore the communication caps.
Assume $\htau\ge\tau$ and consider phase
$i$. Let $n_i=|W_i|-1$ be the number of nodes of $W_i$ other than $s$, so
$n_0=n-1$. Let $S=\sum_v S_v$ be the total number of tokens that succeed in
phase $i$.
\begin{itemize}
  \item \emph{Upper bound on $S$.} A red node $v$ makes $r$ creation trials and creates at most $r$ tokens,
        so $S_v\le r$; and if $v$ does not join $D_i$, then $S_v<r/16$. There
        are at most $n_i$ red nodes, so $S\le r|D_i|+rn_i/16$.
  \item \emph{Lower bound on $S$.} We first observe that there exists a comparator with large (expected) value. Pick the paths of
        Lemma~\ref{lem:exist intuit} for $W=W_i$. Before the colouring, pick
        $r$ of these paths at every node $v\in W_i\setminus\{s\}$. A path picked at $v$ is kept if
        $v$ is red and the other endpoint is blue; the two endpoints are
        distinct, so this has probability $1/4$ when both are non-source
        nodes and $1/2$ when the other endpoint is $s$.
        A kept path starts at $v$ and is cut at its first blue node.
        A path picked at both endpoints is kept at most once.
        The kept paths fulfill the requirements of a comparator: each red node starts at most $r$ of
        them, so the injection of each red node is at most $r$, and they inherit the congestion bounds, i.e., no more than $4$ paths cross a single edge. The value $X$ of this comparator is a
        random variable over the colours. Each of the $rn_i$ picked
        paths is kept with probability at least $1/4$, so
        $\E[X]\ge rn_i/4$. By
        Subsection~\ref{sec:walks-intuit}, for every fixed colouring the
        expected number of tokens that succeed is at least $X/2$, so
        $\E[S]\ge\E[X]/2\ge rn_i/8$.
\end{itemize}
Together, $r\,\E|D_i|+rn_i/16\ge\E[S]\ge rn_i/8$, so
$\E|D_i|\ge n_i/16$.
Returning to the capped implementation, the probability of any overflow
in a phase is less than $1/32$, uniformly over the colouring. An overflow
can lose at most $n_i$ removals, so the actual phase still has
$\E|D_i|\ge n_i/32$ (Lemma~\ref{lem:main-shrink}).

\paragraph*{From expectation to w.h.p.} Since $n_{i+1}=n_i-|D_i|$, the previous
paragraph gives
\[
 \E[n_{i+1}\mid\text{phases }0,\dots,i-1]\le\frac{31}{32}\,n_i.
\]
Taking expectations, $\E[n_{i+1}]\le\frac{31}{32}\,\E[n_i]$. Fix any
constant $b>0$, and let $\Phi=c\log n$ with $c\ge(b+1)/\log\frac{32}{31}$.
Then
\[
  \E[n_\Phi]\;\le\;\Bigl(\tfrac{31}{32}\Bigr)^{\Phi}(n-1)
  \;<\;n^{1-c\log\frac{32}{31}}\;\le\;n^{-b}.
\] Since $n_\Phi$ is a
nonnegative integer, Markov's inequality gives
\[
  \Pr[W_\Phi\ne\{s\}]=\Pr[n_\Phi\ge1]\le\E[n_\Phi]\le n^{-b}.
\]
No single phase needs to remove many nodes with high probability; it suffices
that the expected number of remaining nodes decreases by a constant factor in
every phase. 
The nodes check whether $W_\Phi=\{s\}$ over a BFS tree rooted at $s$ in $O(\operatorname{diam}(G))$ rounds. If not, the guess
$\htau$ failed.

\subsection{Putting It Together}\label{sec:together}
The nodes try the guesses $\htau=1,2,4,\dots$ for $\tau$ and run
$\texttt{TryBroadcast}(\htau)$ for each (Subsection~\ref{sec:guess-intuit}).
$\texttt{TryBroadcast}(\htau)$ first builds the hierarchy
$V=W_0\supset\dots\supset W_\Phi=\{s\}$ in $\Phi=O(\log n)$ phases
(Subsection~\ref{sec:build}). In phase $i$, the nodes of $W_i$ are coloured red and blue at random and try to establish many short paths with low congestion between red and blue nodes. If $\htau\ge\tau$, short paths with low congestion
exist (Lemma~\ref{lem:exist intuit}), and give a comparator of $X$ paths with $\mathbb{E}[X]=\Omega(r(|W_i|-1))$.
Instead of looking for these paths directly, the nodes minimize the objective
$F$ over pseudoflows (Subsection~\ref{sec:relax}): with mirror-prox and
Sherman's regularizer, they compute in $O(H\log^2n)$ rounds a pseudoflow with
$F\le-X/4$
(Lemma~\ref{lem:localpf}, Subsection~\ref{sec:convex}). Tokens that perform
random walks on this pseudoflow turn it back into paths: in expectation, at
least $X/2$ tokens succeed, each giving a path of length $O(\htau)$, and w.h.p.\ these paths have congestion $O(\log n)$
(Subsection~\ref{sec:walks-intuit}). The red nodes that get at least $r/16$
paths form $D_i$ and leave $W_i$. If $\htau\ge\tau$, this removes a constant
fraction of $W_i\setminus\{s\}$ in expectation, so $W_\Phi=\{s\}$ w.h.p.
Finally, the packets travel down the hierarchy in reverse order: once all
nodes of $W_{i+1}$ hold all $k$ packets, the nodes of $D_i$ receive them over
their paths in $\widetilde O(\htau)$ rounds (Lemma~\ref{lem:alongpaths},
Subsection~\ref{sec:structure}).

This delivers all packets whenever $W_\Phi=\{s\}$, for every guess $\htau$,
so a guess $\htau<\tau$ can only cost time and never causes an error. Building
the hierarchy takes $O(\htau\log^3n)$ rounds and broadcasting along it
$\widetilde O(\htau)$ rounds, so $\texttt{TryBroadcast}(\htau)$ takes
$\widetilde O(\htau)$ rounds. The first guess with $\htau\ge\tau$ is less
than $2\tau$ and succeeds w.h.p., and the costs of the guesses up to it form a
geometric series. So the whole broadcast takes $\widetilde O(\tau)$ rounds
w.h.p., as claimed in Theorem~\ref{thm:main}.

\section{Conclusion}\label{sec:conclusion}
This paper closes the open problem of broadcasting $k$
packets in CONGEST. We give a universally optimal algorithm, i.e., an
algorithm that, on every graph $G$, completes the broadcast within a
polylogarithmic factor of the optimal number of rounds for $G$. Our algorithm
achieves a factor of $O(\log^3 n)$ with high probability.

The algorithm builds a nested hierarchy of $O(\log n)$ sets of nodes, from
$V$ down to the source, and broadcasts along it in reverse order: the nodes
of each set receive the packets from the next, smaller set along many short
paths with low congestion. To build these paths, we relax them to a
pseudoflow, which, unlike a flow, can be computed by local changes. We
compute the pseudoflow by distributed convex optimization, using mirror-prox
with Sherman's regularizer.

More broadly, our result says something about the value of knowing the
network. For broadcast, knowing the topology in advance is worth at most a
polylogarithmic factor. For which other distributed tasks is knowledge of the topology worth so
little?

\section*{Use of AI tools}
Our major results were obtained with substantial assistance from large language
models (LLMs). In particular, most of the proofs in this paper were initially
generated by OpenAI GPT-6 Pro and were subsequently carefully checked and verified
by the authors. The authors take full responsibility for the correctness of all
results and arguments presented in the paper.

\newpage
\bibliographystyle{ACM-Reference-Format}
\bibliography{bibtex}

%%% -*-BibTeX-*-
%%% Do NOT edit. File created by BibTeX with style
%%% ACM-Reference-Format-Journals [18-Jan-2012].

\begin{thebibliography}{37}

%%% ====================================================================
%%% NOTE TO THE USER: you can override these defaults by providing
%%% customized versions of any of these macros before the \bibliography
%%% command.  Each of them MUST provide its own final punctuation,
%%% except for \shownote{} and \showURL{}.  The latter does
%%% not use final punctuation, in order to avoid confusing it with
%%% the Web address.
%%%
%%% To suppress output of a particular field, define its macro to expand
%%% to an empty string, or better, \unskip, like this:
%%%
%%% \newcommand{\showURL}[1]{\unskip}   % LaTeX syntax
%%%
%%% \def \showURL #1{\unskip}           % plain TeX syntax
%%%
%%% ====================================================================

\ifx \showCODEN    \undefined \def \showCODEN     #1{\unskip}     \fi
\ifx \showISBNx    \undefined \def \showISBNx     #1{\unskip}     \fi
\ifx \showISBNxiii \undefined \def \showISBNxiii  #1{\unskip}     \fi
\ifx \showISSN     \undefined \def \showISSN      #1{\unskip}     \fi
\ifx \showLCCN     \undefined \def \showLCCN      #1{\unskip}     \fi
\ifx \shownote     \undefined \def \shownote      #1{#1}          \fi
\ifx \showarticletitle \undefined \def \showarticletitle #1{#1}   \fi
\ifx \showURL      \undefined \def \showURL       {\relax}        \fi
% The following commands are used for tagged output and should be
% invisible to TeX
\providecommand\bibfield[2]{#2}
\providecommand\bibinfo[2]{#2}
\providecommand\natexlab[1]{#1}
\providecommand\showeprint[2][]{arXiv:#2}
\makeatletter
\@ifundefined{NAT@parse@date}{}{\let\NAT@parse@date@orig\NAT@parse@date}
\@ifundefined{NAT@parse@date}{}{\def\NAT@parse@date#1#2#3#4#5#6@@{\NAT@parse@date@orig#1#2#3#4#5#6@@\def\NAT@tempyear{0000}\def\NAT@tempexlab{{?}}\ifx\NAT@year\NAT@tempyear\ifx\NAT@exlab\NAT@tempexlab\def\NAT@date{[n.\,d.]}\else\edef\NAT@date{[n.\,d.]\NAT@exlab}\fi\fi}}
\makeatother

\bibitem[Anagnostides et~al\mbox{.}(2023)]%
        {ALH+23}
\bibfield{author}{\bibinfo{person}{Ioannis Anagnostides}, \bibinfo{person}{Christoph Lenzen}, \bibinfo{person}{Bernhard Haeupler}, \bibinfo{person}{Goran Zuzic}, {and} \bibinfo{person}{Themis Gouleakis}.} \bibinfo{year}{2023}\natexlab{}.
\newblock \showarticletitle{Almost Universally Optimal Distributed {Laplacian} Solvers via Low-Congestion Shortcuts}.
\newblock \bibinfo{journal}{\emph{Distributed Computing}}  \bibinfo{volume}{36} (\bibinfo{year}{2023}), \bibinfo{pages}{475--499}.
\newblock
\href{https://doi.org/10.1007/s00446-023-00454-0}{doi:\nolinkurl{10.1007/s00446-023-00454-0}}


\bibitem[Becker et~al\mbox{.}(2021)]%
        {BFKL21}
\bibfield{author}{\bibinfo{person}{Ruben Becker}, \bibinfo{person}{Sebastian Forster}, \bibinfo{person}{Andreas Karrenbauer}, {and} \bibinfo{person}{Christoph Lenzen}.} \bibinfo{year}{2021}\natexlab{}.
\newblock \showarticletitle{Near-Optimal Approximate Shortest Paths and Transshipment in Distributed and Streaming Models}.
\newblock \bibinfo{journal}{\emph{SIAM J. Comput.}} \bibinfo{volume}{50}, \bibinfo{number}{3} (\bibinfo{year}{2021}), \bibinfo{pages}{815--856}.
\newblock
\href{https://doi.org/10.1137/19M1286955}{doi:\nolinkurl{10.1137/19M1286955}}
\newblock
\shownote{Preliminary version appeared in DISC 2017}.


\bibitem[Bubeck(2015)]%
        {Bub15}
\bibfield{author}{\bibinfo{person}{S{\'e}bastien Bubeck}.} \bibinfo{year}{2015}\natexlab{}.
\newblock \showarticletitle{Convex Optimization: Algorithms and Complexity}.
\newblock \bibinfo{journal}{\emph{Foundations and Trends in Machine Learning}} \bibinfo{volume}{8}, \bibinfo{number}{3--4} (\bibinfo{year}{2015}), \bibinfo{pages}{231--357}.
\newblock
\href{https://doi.org/10.1561/2200000050}{doi:\nolinkurl{10.1561/2200000050}}


\bibitem[Censor-Hillel et~al\mbox{.}(2014)]%
        {CGK14}
\bibfield{author}{\bibinfo{person}{Keren Censor-Hillel}, \bibinfo{person}{Mohsen Ghaffari}, {and} \bibinfo{person}{Fabian Kuhn}.} \bibinfo{year}{2014}\natexlab{}.
\newblock \showarticletitle{Distributed Connectivity Decomposition}. In \bibinfo{booktitle}{\emph{Proceedings of the ACM Symposium on Principles of Distributed Computing (PODC)}}. \bibinfo{publisher}{ACM}, \bibinfo{address}{New York, NY, USA}, \bibinfo{pages}{156--165}.
\newblock


\bibitem[Chandra et~al\mbox{.}(2024)]%
        {CCD+24}
\bibfield{author}{\bibinfo{person}{Shashwat Chandra}, \bibinfo{person}{Yi-Jun Chang}, \bibinfo{person}{Michal Dory}, \bibinfo{person}{Mohsen Ghaffari}, {and} \bibinfo{person}{Dean Leitersdorf}.} \bibinfo{year}{2024}\natexlab{}.
\newblock \showarticletitle{Fast Broadcast in Highly Connected Networks}. In \bibinfo{booktitle}{\emph{Proceedings of the 36th ACM Symposium on Parallelism in Algorithms and Architectures (SPAA 2024)}}. \bibinfo{publisher}{ACM}, \bibinfo{address}{New York, NY, USA}, \bibinfo{pages}{331--343}.
\newblock
\href{https://doi.org/10.1145/3626183.3659959}{doi:\nolinkurl{10.1145/3626183.3659959}}


\bibitem[Chang and Saranurak(2020)]%
        {CS20}
\bibfield{author}{\bibinfo{person}{Yi-Jun Chang} {and} \bibinfo{person}{Thatchaphol Saranurak}.} \bibinfo{year}{2020}\natexlab{}.
\newblock \showarticletitle{Deterministic Distributed Expander Decomposition and Routing with Applications in Distributed Derandomization}. In \bibinfo{booktitle}{\emph{2020 IEEE 61st Annual Symposium on Foundations of Computer Science (FOCS)}}. \bibinfo{publisher}{IEEE Computer Society}, \bibinfo{address}{Los Alamitos, CA, USA}, \bibinfo{pages}{377--388}.
\newblock
\href{https://doi.org/10.1109/FOCS46700.2020.00043}{doi:\nolinkurl{10.1109/FOCS46700.2020.00043}}


\bibitem[Chuzhoy et~al\mbox{.}(2020)]%
        {CPT20}
\bibfield{author}{\bibinfo{person}{Julia Chuzhoy}, \bibinfo{person}{Merav Parter}, {and} \bibinfo{person}{Zihan Tan}.} \bibinfo{year}{2020}\natexlab{}.
\newblock \showarticletitle{On Packing Low-Diameter Spanning Trees}. In \bibinfo{booktitle}{\emph{47th International Colloquium on Automata, Languages, and Programming (ICALP 2020)}} \emph{(\bibinfo{series}{Leibniz International Proceedings in Informatics (LIPIcs)}, Vol.~\bibinfo{volume}{168})}. \bibinfo{publisher}{Schloss Dagstuhl -- Leibniz-Zentrum f{\"u}r Informatik}, \bibinfo{address}{Dagstuhl, Germany}, \bibinfo{pages}{33:1--33:18}.
\newblock
\showeprint[arxiv]{2006.07486}~[cs.DS]
\href{https://doi.org/10.4230/LIPIcs.ICALP.2020.33}{doi:\nolinkurl{10.4230/LIPIcs.ICALP.2020.33}}
\newblock
\shownote{Full version: arXiv:2006.07486; lemma numbering refers to the full version}.


\bibitem[Cohen et~al\mbox{.}(2021)]%
        {CST21}
\bibfield{author}{\bibinfo{person}{Michael~B. Cohen}, \bibinfo{person}{Aaron Sidford}, {and} \bibinfo{person}{Kevin Tian}.} \bibinfo{year}{2021}\natexlab{}.
\newblock \showarticletitle{Relative {Lipschitzness} in Extragradient Methods and a Direct Recipe for Acceleration}. In \bibinfo{booktitle}{\emph{12th Innovations in Theoretical Computer Science Conference (ITCS 2021)}} \emph{(\bibinfo{series}{Leibniz International Proceedings in Informatics (LIPIcs)}, Vol.~\bibinfo{volume}{185})}. \bibinfo{publisher}{Schloss Dagstuhl -- Leibniz-Zentrum f{\"u}r Informatik}, \bibinfo{address}{Dagstuhl, Germany}, \bibinfo{pages}{62:1--62:18}.
\newblock
\href{https://doi.org/10.4230/LIPIcs.ITCS.2021.62}{doi:\nolinkurl{10.4230/LIPIcs.ITCS.2021.62}}


\bibitem[Cooper et~al\mbox{.}(2016)]%
        {CRR16}
\bibfield{author}{\bibinfo{person}{Colin Cooper}, \bibinfo{person}{Tomasz Radzik}, {and} \bibinfo{person}{Nicolas Rivera}.} \bibinfo{year}{2016}\natexlab{}.
\newblock \showarticletitle{The Coalescing-Branching Random Walk on Expanders and the Dual Epidemic Process}. In \bibinfo{booktitle}{\emph{Proceedings of the 2016 ACM Symposium on Principles of Distributed Computing (PODC 2016)}}. \bibinfo{publisher}{ACM}, \bibinfo{address}{New York, NY, USA}, \bibinfo{pages}{461--467}.
\newblock
\href{https://doi.org/10.1145/2933057.2933119}{doi:\nolinkurl{10.1145/2933057.2933119}}


\bibitem[Das~Sarma et~al\mbox{.}(2012)]%
        {DHK+12}
\bibfield{author}{\bibinfo{person}{Atish Das~Sarma}, \bibinfo{person}{Stephan Holzer}, \bibinfo{person}{Liah Kor}, \bibinfo{person}{Amos Korman}, \bibinfo{person}{Danupon Nanongkai}, \bibinfo{person}{Gopal Pandurangan}, \bibinfo{person}{David Peleg}, {and} \bibinfo{person}{Roger Wattenhofer}.} \bibinfo{year}{2012}\natexlab{}.
\newblock \showarticletitle{Distributed Verification and Hardness of Distributed Approximation}.
\newblock \bibinfo{journal}{\emph{SIAM J. Comput.}} \bibinfo{volume}{41}, \bibinfo{number}{5} (\bibinfo{year}{2012}), \bibinfo{pages}{1235--1265}.
\newblock
\href{https://doi.org/10.1137/11085178X}{doi:\nolinkurl{10.1137/11085178X}}


\bibitem[de~Vos(2023)]%
        {dV23}
\bibfield{author}{\bibinfo{person}{Tijn de Vos}.} \bibinfo{year}{2023}\natexlab{}.
\newblock \showarticletitle{Minimum Cost Flow in the {CONGEST} Model}. In \bibinfo{booktitle}{\emph{Structural Information and Communication Complexity (SIROCCO 2023)}} \emph{(\bibinfo{series}{Lecture Notes in Computer Science}, Vol.~\bibinfo{volume}{13892})}. \bibinfo{publisher}{Springer}, \bibinfo{address}{Cham, Switzerland}, \bibinfo{pages}{406--426}.
\newblock
\showeprint[arxiv]{2304.01600}~[cs.DS]
\href{https://doi.org/10.1007/978-3-031-32733-9_18}{doi:\nolinkurl{10.1007/978-3-031-32733-9_18}}


\bibitem[Emdin et~al\mbox{.}(2026)]%
        {EGP26}
\bibfield{author}{\bibinfo{person}{Grigorii Emdin}, \bibinfo{person}{Rachid Guerraoui}, {and} \bibinfo{person}{Anton Paramonov}.} \bibinfo{year}{2026}\natexlab{}.
\newblock \bibinfo{title}{On the Completion Time of Broadcast}.
\newblock
\showeprint[arxiv]{2611.37489}~[cs.DC]
\href{https://doi.org/10.48550/arXiv.2611.37489}{doi:\nolinkurl{10.48550/arXiv.2611.37489}}


\bibitem[Forster et~al\mbox{.}(2022)]%
        {FGL+21}
\bibfield{author}{\bibinfo{person}{Sebastian Forster}, \bibinfo{person}{Gramoz Goranci}, \bibinfo{person}{Yang~P. Liu}, \bibinfo{person}{Richard Peng}, \bibinfo{person}{Xiaorui Sun}, {and} \bibinfo{person}{Mingquan Ye}.} \bibinfo{year}{2022}\natexlab{}.
\newblock \showarticletitle{Minor Sparsifiers and the Distributed {Laplacian} Paradigm}. In \bibinfo{booktitle}{\emph{2021 IEEE 62nd Annual Symposium on Foundations of Computer Science (FOCS)}}. \bibinfo{publisher}{IEEE Computer Society}, \bibinfo{address}{Los Alamitos, CA, USA}, \bibinfo{pages}{989--999}.
\newblock
\href{https://doi.org/10.1109/FOCS52979.2021.00099}{doi:\nolinkurl{10.1109/FOCS52979.2021.00099}}


\bibitem[Garay et~al\mbox{.}(1993)]%
        {GKP93}
\bibfield{author}{\bibinfo{person}{Juan~A. Garay}, \bibinfo{person}{Shay Kutten}, {and} \bibinfo{person}{David Peleg}.} \bibinfo{year}{1993}\natexlab{}.
\newblock \showarticletitle{A Sub-Linear Time Distributed Algorithm for Minimum-Weight Spanning Trees}. In \bibinfo{booktitle}{\emph{Proceedings of the 34th Annual Symposium on Foundations of Computer Science (FOCS)}}. \bibinfo{publisher}{IEEE}, \bibinfo{pages}{659--668}.
\newblock
\href{https://doi.org/10.1109/SFCS.1993.366821}{doi:\nolinkurl{10.1109/SFCS.1993.366821}}


\bibitem[Garg and K{\"o}nemann(2007)]%
        {GK07}
\bibfield{author}{\bibinfo{person}{Naveen Garg} {and} \bibinfo{person}{Jochen K{\"o}nemann}.} \bibinfo{year}{2007}\natexlab{}.
\newblock \showarticletitle{Faster and Simpler Algorithms for Multicommodity Flow and Other Fractional Packing Problems}.
\newblock \bibinfo{journal}{\emph{SIAM J. Comput.}} \bibinfo{volume}{37}, \bibinfo{number}{2} (\bibinfo{year}{2007}), \bibinfo{pages}{630--652}.
\newblock
\href{https://doi.org/10.1137/S0097539704446232}{doi:\nolinkurl{10.1137/S0097539704446232}}


\bibitem[Ghaffari(2015)]%
        {Gha15}
\bibfield{author}{\bibinfo{person}{Mohsen Ghaffari}.} \bibinfo{year}{2015}\natexlab{}.
\newblock \showarticletitle{Distributed Broadcast Revisited: Towards Universal Optimality}. In \bibinfo{booktitle}{\emph{Automata, Languages, and Programming (ICALP 2015)}} \emph{(\bibinfo{series}{Lecture Notes in Computer Science}, Vol.~\bibinfo{volume}{9135})}. \bibinfo{publisher}{Springer}, \bibinfo{address}{Berlin, Heidelberg}, \bibinfo{pages}{638--649}.
\newblock
\href{https://doi.org/10.1007/978-3-662-47666-6_51}{doi:\nolinkurl{10.1007/978-3-662-47666-6_51}}


\bibitem[Ghaffari et~al\mbox{.}(2021)]%
        {GHZ21}
\bibfield{author}{\bibinfo{person}{Mohsen Ghaffari}, \bibinfo{person}{Bernhard Haeupler}, {and} \bibinfo{person}{Goran Zuzic}.} \bibinfo{year}{2021}\natexlab{}.
\newblock \showarticletitle{Hop-Constrained Oblivious Routing}. In \bibinfo{booktitle}{\emph{Proceedings of the 53rd Annual ACM SIGACT Symposium on Theory of Computing (STOC)}}. \bibinfo{publisher}{ACM}, \bibinfo{address}{New York, NY, USA}.
\newblock
\showeprint[arxiv]{2011.10446}


\bibitem[Ghaffari et~al\mbox{.}(2018)]%
        {GKK+18}
\bibfield{author}{\bibinfo{person}{Mohsen Ghaffari}, \bibinfo{person}{Andreas Karrenbauer}, \bibinfo{person}{Fabian Kuhn}, \bibinfo{person}{Christoph Lenzen}, {and} \bibinfo{person}{Boaz Patt-Shamir}.} \bibinfo{year}{2018}\natexlab{}.
\newblock \showarticletitle{Near-Optimal Distributed Maximum Flow}.
\newblock \bibinfo{journal}{\emph{SIAM J. Comput.}} \bibinfo{volume}{47}, \bibinfo{number}{6} (\bibinfo{year}{2018}), \bibinfo{pages}{2078--2117}.
\newblock
\href{https://doi.org/10.1137/17M113277X}{doi:\nolinkurl{10.1137/17M113277X}}
\newblock
\shownote{Preliminary version in PODC 2015}.


\bibitem[Ghaffari and Kuhn(2013)]%
        {GK13}
\bibfield{author}{\bibinfo{person}{Mohsen Ghaffari} {and} \bibinfo{person}{Fabian Kuhn}.} \bibinfo{year}{2013}\natexlab{}.
\newblock \showarticletitle{Distributed Minimum Cut Approximation}. In \bibinfo{booktitle}{\emph{Distributed Computing (DISC 2013)}} \emph{(\bibinfo{series}{Lecture Notes in Computer Science})}. \bibinfo{publisher}{Springer}, \bibinfo{address}{Berlin, Heidelberg}, \bibinfo{pages}{1--15}.
\newblock


\bibitem[Ghaffari et~al\mbox{.}(2017)]%
        {GKS17}
\bibfield{author}{\bibinfo{person}{Mohsen Ghaffari}, \bibinfo{person}{Fabian Kuhn}, {and} \bibinfo{person}{Hsin-Hao Su}.} \bibinfo{year}{2017}\natexlab{}.
\newblock \showarticletitle{Distributed {MST} and Routing in Almost Mixing Time}. In \bibinfo{booktitle}{\emph{Proceedings of the ACM Symposium on Principles of Distributed Computing (PODC 2017)}}. \bibinfo{publisher}{Association for Computing Machinery}, \bibinfo{address}{New York, NY, USA}, \bibinfo{pages}{131--140}.
\newblock
\href{https://doi.org/10.1145/3087801.3087827}{doi:\nolinkurl{10.1145/3087801.3087827}}


\bibitem[Ghaffari and Li(2018)]%
        {GL18}
\bibfield{author}{\bibinfo{person}{Mohsen Ghaffari} {and} \bibinfo{person}{Jason Li}.} \bibinfo{year}{2018}\natexlab{}.
\newblock \showarticletitle{New Distributed Algorithms in Almost Mixing Time via Transformations from Parallel Algorithms}. In \bibinfo{booktitle}{\emph{32nd International Symposium on Distributed Computing (DISC 2018)}} \emph{(\bibinfo{series}{Leibniz International Proceedings in Informatics (LIPIcs)}, Vol.~\bibinfo{volume}{121})}. \bibinfo{publisher}{Schloss Dagstuhl -- Leibniz-Zentrum f{\"u}r Informatik}, \bibinfo{address}{Dagstuhl, Germany}, \bibinfo{pages}{31:1--31:16}.
\newblock
\showeprint[arxiv]{1805.04764}~[cs.DS]
\href{https://doi.org/10.4230/LIPIcs.DISC.2018.31}{doi:\nolinkurl{10.4230/LIPIcs.DISC.2018.31}}


\bibitem[Haeupler et~al\mbox{.}(2023)]%
        {HHS23}
\bibfield{author}{\bibinfo{person}{Bernhard Haeupler}, \bibinfo{person}{D.~Ellis Hershkowitz}, {and} \bibinfo{person}{Thatchaphol Saranurak}.} \bibinfo{year}{2023}\natexlab{}.
\newblock \showarticletitle{Maximum Length-Constrained Flows and Disjoint Paths: Distributed, Deterministic, and Fast}. In \bibinfo{booktitle}{\emph{Proceedings of the 55th Annual ACM Symposium on Theory of Computing (STOC 2023)}}. \bibinfo{publisher}{Association for Computing Machinery}, \bibinfo{address}{New York, NY, USA}, \bibinfo{pages}{1371--1383}.
\newblock
\showeprint[arxiv]{2111.01422}~[cs.DS]
\href{https://doi.org/10.1145/3564246.3585202}{doi:\nolinkurl{10.1145/3564246.3585202}}


\bibitem[Haeupler et~al\mbox{.}(2022)]%
        {HRG22}
\bibfield{author}{\bibinfo{person}{Bernhard Haeupler}, \bibinfo{person}{Harald R{\"a}cke}, {and} \bibinfo{person}{Mohsen Ghaffari}.} \bibinfo{year}{2022}\natexlab{}.
\newblock \showarticletitle{Hop-Constrained Expander Decompositions, Oblivious Routing, and Distributed Universal Optimality}. In \bibinfo{booktitle}{\emph{Proceedings of the 54th Annual ACM SIGACT Symposium on Theory of Computing (STOC 2022)}}. \bibinfo{publisher}{Association for Computing Machinery}, \bibinfo{address}{New York, NY, USA}, \bibinfo{pages}{1325--1338}.
\newblock
\href{https://doi.org/10.1145/3519935.3520026}{doi:\nolinkurl{10.1145/3519935.3520026}}


\bibitem[Haeupler et~al\mbox{.}(2021)]%
        {HWZ21}
\bibfield{author}{\bibinfo{person}{Bernhard Haeupler}, \bibinfo{person}{David Wajc}, {and} \bibinfo{person}{Goran Zuzic}.} \bibinfo{year}{2021}\natexlab{}.
\newblock \showarticletitle{Universally-Optimal Distributed Algorithms for Known Topologies}. In \bibinfo{booktitle}{\emph{Proceedings of the 53rd Annual ACM SIGACT Symposium on Theory of Computing (STOC)}}. \bibinfo{publisher}{ACM}, \bibinfo{address}{New York, NY, USA}, \bibinfo{pages}{1166--1179}.
\newblock
\showeprint[arxiv]{2104.03932}
\href{https://doi.org/10.1145/3406325.3451081}{doi:\nolinkurl{10.1145/3406325.3451081}}


\bibitem[Leighton et~al\mbox{.}(1994)]%
        {LMR94}
\bibfield{author}{\bibinfo{person}{Frank~Thomson Leighton}, \bibinfo{person}{Bruce~M. Maggs}, {and} \bibinfo{person}{Satish~B. Rao}.} \bibinfo{year}{1994}\natexlab{}.
\newblock \showarticletitle{Packet Routing and Job-Shop Scheduling in {$O$}(Congestion + Dilation) Steps}.
\newblock \bibinfo{journal}{\emph{Combinatorica}} \bibinfo{volume}{14}, \bibinfo{number}{2} (\bibinfo{year}{1994}), \bibinfo{pages}{167--186}.
\newblock


\bibitem[Leighton and Rao(1999)]%
        {LR99}
\bibfield{author}{\bibinfo{person}{Tom Leighton} {and} \bibinfo{person}{Satish Rao}.} \bibinfo{year}{1999}\natexlab{}.
\newblock \showarticletitle{Multicommodity Max-Flow Min-Cut Theorems and Their Use in Designing Approximation Algorithms}.
\newblock \bibinfo{journal}{\emph{J. ACM}} \bibinfo{volume}{46}, \bibinfo{number}{6} (\bibinfo{year}{1999}), \bibinfo{pages}{787--832}.
\newblock


\bibitem[Nash-Williams(1961)]%
        {NW61}
\bibfield{author}{\bibinfo{person}{C.~St. J.~A. Nash-Williams}.} \bibinfo{year}{1961}\natexlab{}.
\newblock \showarticletitle{Edge-Disjoint Spanning Trees of Finite Graphs}.
\newblock \bibinfo{journal}{\emph{Journal of the London Mathematical Society}} \bibinfo{volume}{s1-36}, \bibinfo{number}{1} (\bibinfo{year}{1961}), \bibinfo{pages}{445--450}.
\newblock


\bibitem[Nemirovski(2004)]%
        {Nem04}
\bibfield{author}{\bibinfo{person}{Arkadi Nemirovski}.} \bibinfo{year}{2004}\natexlab{}.
\newblock \showarticletitle{Prox-Method with Rate of Convergence {$O(1/t)$} for Variational Inequalities with {Lipschitz} Continuous Monotone Operators and Smooth Convex-Concave Saddle Point Problems}.
\newblock \bibinfo{journal}{\emph{SIAM Journal on Optimization}} \bibinfo{volume}{15}, \bibinfo{number}{1} (\bibinfo{year}{2004}), \bibinfo{pages}{229--251}.
\newblock
\href{https://doi.org/10.1137/S1052623403425629}{doi:\nolinkurl{10.1137/S1052623403425629}}


\bibitem[Nemirovsky and Yudin(1983)]%
        {NY83}
\bibfield{author}{\bibinfo{person}{A.~S. Nemirovsky} {and} \bibinfo{person}{D.~B. Yudin}.} \bibinfo{year}{1983}\natexlab{}.
\newblock \bibinfo{booktitle}{\emph{Problem Complexity and Method Efficiency in Optimization}}.
\newblock \bibinfo{publisher}{John Wiley \& Sons}, \bibinfo{address}{Chichester, UK}.
\newblock
\showISBNx{9780471103455}
\urldef\tempurl%
\url{https://www2.isye.gatech.edu/~nemirovs/Nemirovskii_Yudin_1983.pdf}
\showURL{%
\tempurl}


\bibitem[Nesterov(2005)]%
        {Nes05}
\bibfield{author}{\bibinfo{person}{Yu. Nesterov}.} \bibinfo{year}{2005}\natexlab{}.
\newblock \showarticletitle{Smooth Minimization of Non-Smooth Functions}.
\newblock \bibinfo{journal}{\emph{Mathematical Programming}} \bibinfo{volume}{103}, \bibinfo{number}{1} (\bibinfo{year}{2005}), \bibinfo{pages}{127--152}.
\newblock
\href{https://doi.org/10.1007/s10107-004-0552-5}{doi:\nolinkurl{10.1007/s10107-004-0552-5}}


\bibitem[Paramonov and Wattenhofer(2026)]%
        {PW26}
\bibfield{author}{\bibinfo{person}{Anton Paramonov} {and} \bibinfo{person}{Roger Wattenhofer}.} \bibinfo{year}{2026}\natexlab{}.
\newblock \showarticletitle{Broadcast in Almost Mixing Time}. In \bibinfo{booktitle}{\emph{43rd International Symposium on Theoretical Aspects of Computer Science (STACS 2026)}} \emph{(\bibinfo{series}{Leibniz International Proceedings in Informatics (LIPIcs)}, Vol.~\bibinfo{volume}{364})}. \bibinfo{publisher}{Schloss Dagstuhl -- Leibniz-Zentrum f{\"u}r Informatik}, \bibinfo{address}{Dagstuhl, Germany}, \bibinfo{pages}{71:1--71:20}.
\newblock
\showeprint[arxiv]{2502.02165}~[cs.DC]
\href{https://doi.org/10.4230/LIPIcs.STACS.2026.71}{doi:\nolinkurl{10.4230/LIPIcs.STACS.2026.71}}


\bibitem[Peleg(2000)]%
        {Pel00}
\bibfield{author}{\bibinfo{person}{David Peleg}.} \bibinfo{year}{2000}\natexlab{}.
\newblock \bibinfo{booktitle}{\emph{Distributed Computing: A Locality-Sensitive Approach}}.
\newblock \bibinfo{publisher}{SIAM}, \bibinfo{address}{Philadelphia, PA, USA}.
\newblock
\showISBNx{9780898714647}
\href{https://doi.org/10.1137/1.9780898719772}{doi:\nolinkurl{10.1137/1.9780898719772}}


\bibitem[R{\"a}cke(2008)]%
        {Rae08}
\bibfield{author}{\bibinfo{person}{Harald R{\"a}cke}.} \bibinfo{year}{2008}\natexlab{}.
\newblock \showarticletitle{Optimal Hierarchical Decompositions for Congestion Minimization in Networks}. In \bibinfo{booktitle}{\emph{Proceedings of the 40th Annual ACM Symposium on Theory of Computing (STOC)}}. \bibinfo{publisher}{ACM}, \bibinfo{address}{New York, NY, USA}, \bibinfo{pages}{255--264}.
\newblock


\bibitem[Rozho{\v{n}} et~al\mbox{.}(2022)]%
        {RGH+22}
\bibfield{author}{\bibinfo{person}{V{\'a}clav Rozho{\v{n}}}, \bibinfo{person}{Christoph Grunau}, \bibinfo{person}{Bernhard Haeupler}, \bibinfo{person}{Goran Zuzic}, {and} \bibinfo{person}{Jason Li}.} \bibinfo{year}{2022}\natexlab{}.
\newblock \showarticletitle{Undirected {$(1+\varepsilon)$}-Shortest Paths via Minor-Aggregates: Near-Optimal Deterministic Parallel and Distributed Algorithms}. In \bibinfo{booktitle}{\emph{Proceedings of the 54th Annual ACM SIGACT Symposium on Theory of Computing (STOC 2022)}}. \bibinfo{publisher}{Association for Computing Machinery}, \bibinfo{address}{New York, NY, USA}, \bibinfo{pages}{478--487}.
\newblock
\href{https://doi.org/10.1145/3519935.3520074}{doi:\nolinkurl{10.1145/3519935.3520074}}


\bibitem[Sherman(2017)]%
        {She17}
\bibfield{author}{\bibinfo{person}{Jonah Sherman}.} \bibinfo{year}{2017}\natexlab{}.
\newblock \showarticletitle{Area-Convexity, {$\ell_\infty$} Regularization, and Undirected Multicommodity Flow}. In \bibinfo{booktitle}{\emph{Proceedings of the 49th Annual ACM SIGACT Symposium on Theory of Computing (STOC)}}. \bibinfo{publisher}{ACM}, \bibinfo{address}{New York, NY, USA}, \bibinfo{pages}{452--460}.
\newblock
\href{https://doi.org/10.1145/3055399.3055501}{doi:\nolinkurl{10.1145/3055399.3055501}}


\bibitem[Tutte(1961)]%
        {Tut61}
\bibfield{author}{\bibinfo{person}{W.~T. Tutte}.} \bibinfo{year}{1961}\natexlab{}.
\newblock \showarticletitle{On the Problem of Decomposing a Graph into $n$ Connected Factors}.
\newblock \bibinfo{journal}{\emph{Journal of the London Mathematical Society}} \bibinfo{volume}{s1-36}, \bibinfo{number}{1} (\bibinfo{year}{1961}), \bibinfo{pages}{221--230}.
\newblock


\bibitem[Zuzic et~al\mbox{.}(2022)]%
        {ZGY+22}
\bibfield{author}{\bibinfo{person}{Goran Zuzic}, \bibinfo{person}{Gramoz Goranci}, \bibinfo{person}{Mingquan Ye}, \bibinfo{person}{Bernhard Haeupler}, {and} \bibinfo{person}{Xiaorui Sun}.} \bibinfo{year}{2022}\natexlab{}.
\newblock \showarticletitle{Universally-Optimal Distributed Shortest Paths and Transshipment via Graph-Based {$\ell_1$}-Oblivious Routing}. In \bibinfo{booktitle}{\emph{Proceedings of the 2022 Annual ACM-SIAM Symposium on Discrete Algorithms (SODA)}}. \bibinfo{publisher}{Society for Industrial and Applied Mathematics}, \bibinfo{address}{Philadelphia, PA, USA}, \bibinfo{pages}{2549--2579}.
\newblock
\href{https://doi.org/10.1137/1.9781611977073.100}{doi:\nolinkurl{10.1137/1.9781611977073.100}}


\end{thebibliography}

\clearpage
\appendix
\section{Proof of the main theorem}\label{app:main-result}\label{sec:main-result}

\begin{theorem}[Restatement of Theorem~\ref{thm:main}]\label{thm:main-formal}
\mainresulttext
\end{theorem}

We use the model of Subsection~\ref{sec:model}, with the same packet-sized
bandwidth for our algorithm and for $\mathrm{OPT}(G,\mathcal I)$.
Fix any constant $\alpha>0$. We choose the algorithm's parameters so that it
finishes within $O(\mathrm{OPT}(G,\mathcal I)\log^3 n)$ rounds with
probability at least $1-n^{-\alpha}$.
All logarithms in this appendix are natural unless a base is displayed.

\subsection{Algorithm}\label{sec:main-algorithm}

Every node $v_i$ executes the following distributed algorithm.
\textsc{BuildBFS} uses standard BFS flooding~\cite{Pel00}, initiated
by $s$. Upon first receiving the message, each node forwards it to
its neighbours, chooses a first sender as its parent $\pi_i$, and
learns its depth $d_i=\operatorname{dist}(s,v_i)$ in the BFS tree
rooted at $s$. Nodes exchange parent choices to determine their
children $C_i$. Aggregating subtree sizes and maximum depths gives
$s$ the values $n=|V|$ and $R=\max_{v\in V}\operatorname{dist}(s,v)$.
The source then broadcasts $(n,R,k,\delta_s)$ down the tree, where
$\delta_s=\deg(s)$. Each node stores $(\pi_i,C_i,d_i)$ and waits
$R-d_i$ rounds after receiving this broadcast to synchronize
completion. \textsc{BuildBFS} returns $(n,R,k,\delta_s)$ to every
node in $O(R)$ CONGEST rounds.
\textsc{BroadcastBFS} pipelines the $k$ packets down this tree:
$s$ sends one packet per round to each child, and other nodes forward
each received packet to their children in the next round. All nodes
receive all packets within $R+k-1$ rounds. This is the deterministic
fallback when $\htau\ge R+k$.

The main work lies in \textsc{BuildPhase}: in phase $\ell$, it returns
the bit $\mathsf{removed}_i$, indicating whether $v_i$ leaves the
remaining set, and local records $\mathcal P_{\ell,i}$ of retained paths.

\begingroup
\raggedbottom
\algtext*{EndIf}
\algtext*{EndFor}
\algtext*{EndLoop}
\setlength{\intextsep}{8pt plus 2pt minus 2pt}

\begin{algorithm}[H]
\caption{\textsc{Broadcast}: executed by node $v_i$}\label{alg:main-broadcast}
\small
\begin{algorithmic}[1]
\Require Source $s$ holds $p_1,\ldots,p_k$; fixed $\alpha>0$.
$N_i$ is the set of neighbours of $v_i$.
\State $(n,R,k,\delta_s)\gets\Call{BuildBFS}{s}$.
  \Comment{$R=\max_{v\in V}\operatorname{dist}(s,v)$, $n=|V|$, $\delta_s=\deg(s)$}
\State $\htau\gets\max\{R,\lceil k/\delta_s\rceil\}$.
\State $B\gets\lceil64\ln(2n)\rceil$. \Comment{Per-edge congestion bound}
\State $\Phi\gets\lceil32(\alpha+2)\ln n\rceil$. \Comment{Number of hierarchy phases}
\Loop
  \If{$\htau\ge R+k$}
    \State \Call{BroadcastBFS}{$k,R$}; \Return.
  \EndIf
  \State $H\gets4\min\{\htau,n-1\}$; $r\gets\lceil k/\htau\rceil$.
  \State $o_i\gets1$. \Comment{$v_i$ remains in $W$}
  \For{$\ell=0,\ldots,\Phi-1$}
    \State $(\mathsf{removed}_i,\mathcal P_{\ell,i})\gets\Call{BuildPhase}{o_i,\ell,r,H,B}$.
    \State $o_i\gets o_i\land\neg\mathsf{removed}_i$.
  \EndFor
  \If{$\left(\bigvee_{v_j\in V\setminus\{s\}}o_j\right)=0$}
    \Comment{Aggregate and broadcast over the BFS tree}
    \For{$\ell=\Phi-1,\ldots,0$}
      \State \Call{SendPackets}{$\mathcal P_{\ell,i},k,\htau,H,B$}.
    \EndFor
    \State \Return.
  \EndIf
  \State $\htau\gets2\htau$.
\EndLoop
\end{algorithmic}
\end{algorithm}

Algorithm~\ref{alg:main-phase} implements one hierarchy phase.
It independently colours the remaining non-source nodes and constructs
paths from red nodes to blue nodes, with $s$ always blue. Fresh randomness
is used in every phase. If the congestion check passes, red nodes with at least
$r/16$ paths are removed; otherwise, the phase removes no nodes.
Removed nodes remain uncoloured in later phases and continue to forward
messages and participate in optimization.

\textsc{Optimize} implements the optimization procedure of
Lemma~\ref{lem:main-optimization} in $O(H\log^2 n)$ CONGEST rounds.
At each node $v_i$, it returns the injection $q_i$ and the incident
arc values $f_i=(f_{i,u},f_{u,i})_{u\in N_i}$.

\textsc{Walks} creates tokens according to the injections and moves them
according to the arc values, for at most $8H$ steps. It returns
$\mathcal S_i$, the IDs of tokens that successfully reached $v_i$;
$\mathsf{prev}_i$, recording where each token first arrived from
(with $\bot$ at its origin); and $\omega_i^{\rm walk}$, the largest
number of tokens requesting the same outgoing edge in one step.

\textsc{InstallPaths} sends acknowledgements from successful blue
endpoints back to the red origins along the predecessor pointers.
It returns the local path records $\mathcal P_i$ and the maximum
outgoing acknowledgement queue size $\omega_i^{\rm ack}$.
Each path record stores its ID and the neighbours towards its red
origin and blue endpoint. Thus $\mathcal P_i(u)$ lists the installed
paths using $\{v_i,u\}$. The global check rejects the phase if any
queue size or installed edge congestion exceeds $B$.

\textsc{FinalizePaths} sends a keep message along each path whose origin
is removed; paths without a keep message are discarded.
For each retained path, it also informs the blue endpoint of the
path's index and the total number of paths at its origin, which
determine the packets to send later. It returns the retained local
path records.

\begin{algorithm}[H]
\caption{\textsc{BuildPhase}$(o_i,\ell,r,H,B)$: executed by node $v_i$}\label{alg:main-phase}
\small
\begin{algorithmic}[1]
\If{$v_i=s$}
  \State $\mathsf{colour}_i\gets\mathsf{blue}$.
\ElsIf{$o_i=1$}
  \State $\mathsf{colour}_i\gets
    \begin{cases}
      \mathsf{red} & \text{w.p. }1/2,\\
      \mathsf{blue} & \text{w.p. }1/2.
    \end{cases}$
\Else
  \State $\mathsf{colour}_i\gets\mathsf{uncoloured}$.
\EndIf
\State $(q_i,f_i)\gets\Call{Optimize}{\mathsf{colour}_i, r,H}$.
  \Comment{Lemma~\ref{lem:main-optimization}}
\State $(\mathcal S_i,\mathsf{prev}_i,\omega_i^{\rm walk})\gets\Call{Walks}{\ell,q_i,f_i,r,H,B}$.
\State $(\mathcal P_i,\omega_i^{\rm ack})\gets\Call{InstallPaths}{\mathcal S_i,\mathsf{prev}_i,H,B}$.
\State For each $u\in N_i$, set $\mathcal P_i(u)\gets\{\zeta\in\mathcal P_i:\mathsf{prev}_i[\zeta]=u\text{ or }\mathsf{next}_i[\zeta]=u\}$.
\State $\omega_i\gets\max(\{0,\omega_i^{\rm walk},\omega_i^{\rm ack}\}\cup\{|\mathcal P_i(u)|:u\in N_i\})$.
\If{$\bigvee_{v_j\in V}(\omega_j>B)$}
  \Comment{Aggregate and broadcast over the BFS tree}
  \State \Return $(0,\emptyset)$.
\EndIf
\State $S_i\gets|\{\zeta\in\mathcal P_i:\mathsf{prev}_i[\zeta]=\bot\}|$.
\State $\mathsf{removed}_i\gets(\mathsf{colour}_i=\mathsf{red}\ \land\ S_i\ge r/16)$.
\State $\mathcal P_i\gets\Call{FinalizePaths}{\mathcal P_i,\mathsf{removed}_i,S_i,H,B}$.
\State \Return $(\mathsf{removed}_i,\mathcal P_i)$.
\end{algorithmic}
\end{algorithm}

In Algorithms~\ref{alg:main-walks}--\ref{alg:main-send}, one
\emph{superround} consists of $B$ CONGEST rounds. All edges operate in
parallel; received messages are processed only after the superround,
so a message moves at most one edge per superround.
In \textsc{Walks} and \textsc{InstallPaths}, each outgoing queue is
ordered by token ID: its first $B$ messages are sent, one per round,
and the rest are discarded. The maximum queue size is recorded before
discarding. All token choices are independent; if $M_i=0$, the ratios
$f_{i,u}/M_i$ are interpreted as zero.

\begin{algorithm}[H]
\caption{\textsc{Walks}$(\ell,q_i,f_i,r,H,B)$: executed by node $v_i$}\label{alg:main-walks}
\small
\begin{algorithmic}[1]
\State $M_i\gets\max\{\sum_{u\in N_i}f_{i,u},\sum_{u\in N_i}f_{u,i}+q_i\}$.
\State $\mathcal A_i\gets\emptyset$; $\mathcal S_i\gets\emptyset$; $\mathsf{prev}_i\gets\emptyset$; $\omega_i\gets0$.
\If{$\mathsf{colour}_i=\mathsf{red}$}
  \For{$j=1,\ldots,r$}
    \State With probability $q_i/r$, add $(\ell,v_i,j)$ to $\mathcal A_i$.
  \EndFor
  \State $\mathsf{prev}_i[\zeta]\gets\bot$ for every $\zeta\in\mathcal A_i$.
\EndIf
\For{$t=1,\ldots,8H$}
  \State Each $\zeta\in\mathcal A_i$ chooses $u\in N_i$ with probability $f_{i,u}/M_i$; otherwise it dies.
  \State $Q_i(u)\gets$ the ordered IDs choosing $u$, for each $u\in N_i$.
  \State $\omega_i\gets\max(\{\omega_i\}\cup\{|Q_i(u)|:u\in N_i\})$.
  \State Send the first $B$ IDs of each $Q_i(u)$ to $u$; discard the rest. \Comment{One superround}
  \State $\mathcal A_i\gets\emptyset$.
  \For{each ID $\zeta$ received from $u$}
    \If{$\mathsf{prev}_i[\zeta]$ is undefined}
      \State $\mathsf{prev}_i[\zeta]\gets u$.
    \EndIf
    \If{$\mathsf{colour}_i=\mathsf{blue}$}
      \State $\mathcal S_i\gets\mathcal S_i\cup\{\zeta\}$.
    \Else
      \State $\mathcal A_i\gets\mathcal A_i\cup\{\zeta\}$.
    \EndIf
  \EndFor
\EndFor
\State Discard the tokens still in $\mathcal A_i$.
\State \Return $(\mathcal S_i,\mathsf{prev}_i,\omega_i)$.
\end{algorithmic}
\end{algorithm}

\begin{algorithm}[H]
\caption{\textsc{InstallPaths}$(\mathcal S_i,\mathsf{prev}_i,H,B)$: executed by node $v_i$}\label{alg:main-install}
\small
\begin{algorithmic}[1]
\State $\mathcal P_i\gets\mathcal S_i$; $\mathcal A_i\gets\mathcal S_i$; $\omega_i\gets0$.
\State $\mathsf{next}_i[\zeta]\gets\bot$ for every $\zeta\in\mathcal S_i$.
\For{$t=1,\ldots,8H$}
  \State $Q_i(u)\gets\{\zeta\in\mathcal A_i:\mathsf{prev}_i[\zeta]=u\}$, ordered by ID, for each $u\in N_i$.
  \State $\omega_i\gets\max(\{\omega_i\}\cup\{|Q_i(u)|:u\in N_i\})$.
  \State Send $\textsc{Ack}(\zeta)$ for the first $B$ IDs of each $Q_i(u)$ to $u$; discard the rest. \Comment{One superround}
  \State $\mathcal A_i\gets\emptyset$.
  \For{each $\textsc{Ack}(\zeta)$ received from $u$}
    \State $\mathcal P_i\gets\mathcal P_i\cup\{\zeta\}$; $\mathsf{next}_i[\zeta]\gets u$.
    \If{$\mathsf{prev}_i[\zeta]\ne\bot$}
      \State $\mathcal A_i\gets\mathcal A_i\cup\{\zeta\}$.
    \EndIf
  \EndFor
\EndFor
\State \Return $(\mathcal P_i,\omega_i)$.
\end{algorithmic}
\end{algorithm}

In \textsc{FinalizePaths} and \textsc{SendPackets}, both endpoints of
each edge sort its installed path IDs and assign the $j$th path to
the $j$th round of every superround. This round is the path's
\emph{slot} on that edge. The assignment remains fixed throughout
the call; a slot is left idle if the path has no message to send.
For each path $\zeta$, $\mathsf{prev}_i[\zeta]$ and
$\mathsf{next}_i[\zeta]$ are the pointers stored in its local path
record, towards the red origin and the blue endpoint, respectively.

\begin{algorithm}[H]
\caption{\textsc{FinalizePaths}$(\mathcal P_i,\mathsf{removed}_i,S_i,H,B)$: executed by node $v_i$}\label{alg:main-finalize}
\small
\begin{algorithmic}[1]
\State Assign fixed edge slots to the paths in $\mathcal P_i$; initially mark no path.
\If{$\mathsf{removed}_i=1$}
  \State Order $\{\zeta\in\mathcal P_i:\mathsf{prev}_i[\zeta]=\bot\}$ as $\zeta_1,\ldots,\zeta_{S_i}$.
  \For{$j=1,\ldots,S_i$}
    \State Mark $\zeta_j$ and queue $\langle\text{``Keep''},\zeta_j,j,S_i\rangle$ towards $\mathsf{next}_i[\zeta_j]$.
  \EndFor
\EndIf
\For{$t=1,\ldots,8H$}
  \State Send and remove queued messages in their paths' slots. \Comment{One superround}
  \For{each received $\langle\text{``Keep''},\zeta,j,S\rangle$}
    \State Mark $\zeta$.
    \If{$\mathsf{next}_i[\zeta]\ne\bot$}
      \State Queue $\langle\text{``Keep''},\zeta,j,S\rangle$ towards $\mathsf{next}_i[\zeta]$.
    \Else
      \State $(j_\zeta,S_\zeta)\gets(j,S)$.
    \EndIf
  \EndFor
\EndFor
\State \Return the marked path records in $\mathcal P_i$.
\end{algorithmic}
\end{algorithm}

\begin{algorithm}[H]
\caption{\textsc{SendPackets}$(\mathcal P_{\ell,i},k,\htau,H,B)$: executed by node $v_i$}\label{alg:main-send}
\small
\begin{algorithmic}[1]
\State Assign fixed edge slots to the retained paths in $\mathcal P_{\ell,i}$.
\State $Q_i[\zeta]\gets\emptyset$ for every $\zeta\in\mathcal P_{\ell,i}$. \Comment{FIFO queues}
\For{each $\zeta\in\mathcal P_{\ell,i}$ with $\mathsf{next}_i[\zeta]=\bot$}
  \State $Q_i[\zeta]\gets\langle(j,p_j):1\le j\le k,\ j\equiv j_\zeta\pmod{S_\zeta}\rangle$, in increasing $j$.
\EndFor
\For{$t=1,\ldots,8H+16\htau$}
  \State For each nonempty $Q_i[\zeta]$ with $\mathsf{prev}_i[\zeta]\ne\bot$, send and remove its head
  \Statex \hspace{\algorithmicindent}towards $\mathsf{prev}_i[\zeta]$ in the slot of $\zeta$, including the path ID. \Comment{One superround}
  \For{each received $(\zeta,j,p_j)$}
    \If{$\mathsf{prev}_i[\zeta]=\bot$}
      \State Store $p_j$ at $v_i$.
    \Else
      \State Append $(j,p_j)$ to $Q_i[\zeta]$.
    \EndIf
  \EndFor
\EndFor
\end{algorithmic}
\end{algorithm}

\endgroup

\subsection{The optimization guarantee}\label{sec:main-optimization}

For disjoint red and blue sets $\Red,\Blue$, replace every edge by its two
arcs and delete all arcs leaving blue nodes. A feasible pseudoflow
$x=(f,q)$ has $0\le f_e\le4$, $0\le q_v\le r$ at red nodes, and
$q_v=0$ elsewhere. Its objective is
\[
 F(x)=\sum_{v\notin\Blue}|\outflow(v)-\inflow(v)-q_v|
       +\frac{\vol(x)}{8H}-\frac{\inj(x)}2,
 \qquad \vol(x)=\sum_e f_e,\quad \inj(x)=\sum_v q_v.
\]
A \emph{comparator} consists of $X$ simple red-to-blue paths of length at
most $H$, with no internal blue node, edge congestion at most $4$, and
at most $r$ paths starting at each red node. Paths form a multiset:
different copies are counted separately. Sending one unit along each
path gives an integral feasible pseudoflow $x^*$ with
\begin{equation}\label{eq:main-comparator-cost}
 F(x^*)\le-3X/8,\qquad \|x^*\|_1\le(H+1)X.
\end{equation}

\begin{lemma}[Local pseudoflow]\label{lem:main-optimization}
Suppose $1\le r\le n$ and $1\le H\le4n$ are integers, and each node
knows $n,r,H$ and its own colour. The deterministic subroutine
$\textsc{Optimize}(\mathsf{colour}_i,r,H)$ takes $O(H\log^2 n)$
CONGEST rounds and returns the local part of a feasible pseudoflow
$x=(f,q)$: the injection $q_i$ and all incident arc values $f_i$, each
with an $O(\log n)$-bit representation. For every comparator of value
$X\ge1$,
\begin{equation}\label{eq:main-pseudoflow}
 F(x)\le F(x^*)+X/8\le-X/4.
\end{equation}
\end{lemma}
\begin{proof}
First exchange colours with neighbours. Use the domain and regularizer
of Appendix~\ref{app:setting}, with
$\nu=2^{-6}n^{-4}$, and set $x^\nu_j=\max\{x^*_j,\nu\}$.
Lemma~\ref{lem:phistar-formal} gives, for every feasible potential $y'$,
\[
 \varphi(x^\nu,y')\le2505(H+1)X\ln n+1/32,
 \qquad F(x^\nu)\le F(x^*)+0.02.
\]
Starting from $w_0=(\nu,\ldots,\nu;0,\ldots,0)$, run the mirror-prox
method of Appendix~\ref{app:mp} for $N=\lceil2^{17}H\ln n\rceil$
iterations, implementing each accurate step by Lemma~\ref{lem:alt-formal}.
Theorem~\ref{thm:mp-formal} and Lemmas~\ref{lem:sherman-formal}
and~\ref{lem:alt-formal}, with
$y'_v=\sign(\outflow_{\bar x}(v)-\inflow_{\bar x}(v)-\bar q_v)$,
give
\[
 F(\bar x)-F(x^*)
 \le\frac{2505(H+1)X\ln n+1/32}{N}+0.04
 \le X/16+0.04.
\]
Here $\bar x$ is the average of the half-iterates. Each of the two
accurate steps in an iteration costs $O(\log n)$ rounds, so the total
is $O(H\log^2 n)$.

For a bounded output encoding, set $\delta=2^{-10}n^{-4}$ and round down:
$x_j=\delta\lfloor\bar x_j/\delta\rfloor$. This preserves feasibility.
There are at most $n^2$ coordinates, each affects at most two imbalances,
and every coefficient in the linear part of $F$ has absolute value at
most $1/2$. Hence
\[
 F(x)-F(\bar x)\le3n^2\delta\le3/4096,
 \qquad
 F(x)-F(x^*)\le X/16+0.04+3/4096<X/8,
\]
where the last inequality uses $X\ge1$. Together with
\eqref{eq:main-comparator-cost}, this proves the guarantee.
The rounded coordinates are multiples of $\delta$ bounded by
$\max\{4,r\}$, so each is encoded by an integer of $O(\log n)$ bits.
Each tail sends its final arc value to the head in one additional round.
Absent arcs and injections are returned as zero.
The procedure does not use a comparator, so it returns a feasible
pseudoflow within the same time even when no positive comparator exists.
\end{proof}

\subsection{From the pseudoflow to installed paths}\label{sec:main-paths}

Fix a guess $\htau$ and a phase, and let $L=8H$ be the maximum walk
length. For the analysis, consider Algorithm~\ref{alg:main-walks}
without congestion limits. For a fixed colouring and pseudoflow,
its tokens are independent. Let $S_v$ count the tokens originating
at $v$ that reach a blue node, and let $S=\sum_v S_v$.

\begin{lemma}[Sampling and installation]\label{lem:main-sampling}
For every fixed colouring and pseudoflow returned by \textsc{Optimize},
the following hold.
\begin{enumerate}[label=(\roman*),nosep]
 \item Without congestion limits, the expected total number of
       crossings of each arc $e$ is at most $f_e$.
       For every comparator of value $X\ge0$, $\E[S]\ge X/2$.
       Each node creates at most $r$ tokens, so $S_v\le r$.
 \item With probability at least $1-\delta_n$, where
       $\delta_n=n^2(2n)^{-64}<1/32$, no token or acknowledgement
       is discarded because of congestion, and the phase passes
       its congestion check.
 \item In every execution, a phase that passes its congestion
       check retains complete simple paths of length at most $L$
       and edge congestion at most $B$. Each removed node is
       the origin of at least $r/16$ retained paths ending at
       blue nodes. If the check fails, no nodes are removed.
\end{enumerate}
In every execution, all communication in the phase except
optimization takes $O(H\log n+R)$ rounds.
\end{lemma}
\begin{proof}
\emph{Expected visits and successes.}
Consider the walks without congestion limits. For a non-blue node $v$,
let $N_t(v)$ be its expected number of active tokens after $t$ steps,
before discarding any tokens at step $L$, and put
$A_t(v)=\sum_{j=0}^tN_j(v)$. Initially $N_0(v)=q_v$.
With $f_{(u,v)}/M_u=0$ when $M_u=0$, we have
\[
 A_0(v)=q_v\le M_v,\qquad
 A_t(v)=q_v+\sum_{u\notin\Blue}\frac{f_{(u,v)}}{M_u}A_{t-1}(u)
       \le q_v+\inflow(v)\le M_v.
\]
The inequality follows inductively. Consequently the expected number
of crossings of $(u,v)$ in the first $L$ steps is at most
$A_{L-1}(u)f_{(u,v)}/M_u\le f_{(u,v)}$.
The expected number of deaths at $v$ is at most
\[
 A_{L-1}(v)\left(1-\frac{\outflow(v)}{M_v}\right)
 \le M_v-\outflow(v)
 \le|\outflow(v)-\inflow(v)-q_v|.
\]
When $M_v=0$, the visit bound gives no active tokens at $v$, and its
contribution is zero. Every token still active after $L$ steps has
crossed $L$ edges. Since the expected total number of edge crossings
is at most $\vol(x)$, at most $\vol(x)/L$ tokens remain active in
expectation. Subtracting the expected numbers of tokens that die or
remain active from the expected number $\inj(x)$ of created tokens gives
\begin{equation}\label{eq:main-successes}
 \E[S]\ge\inj(x)-\dfc(x)-\vol(x)/(8H)=\inj(x)/2-F(x).
\end{equation}
For $X\ge1$, Lemma~\ref{lem:main-optimization} gives $F(x)\le-X/4$,
and the definition of $F$ gives $\inj(x)/2\ge-F(x)\ge X/4$.
Thus $\E[S]\ge X/2$. For $X=0$ this is simply $S\ge0$.
Finally, a red node has only $r$ creation trials, so $S_v\le r$.

\emph{The congestion event.}
For an undirected edge $e$, let $Z_e$ count the distinct tokens that
cross $e$ in the walks without congestion limits. For each potential
token, the event includes
its creation trial and all its walk choices. These indicators are
independent across tokens, and the crossing bound gives $\E[Z_e]\le8$
after adding the two directions. Since
$B=\lceil64\ln(2n)\rceil\ge8e^2$, the Chernoff bound gives
\[
 \Pr[Z_e>B]\le(8e/B)^B\le e^{-B}.
\]
Let $\mathcal E$ be the event that $Z_e\le B$ for every edge. A union
bound over at most $n^2$ edges gives
\begin{equation}\label{eq:main-overflow}
 \Pr[\mathcal E^c]\le n^2e^{-B}\le\delta_n<1/32.
\end{equation}
Use the same random choices for the implemented walks and the walks
without congestion limits. On $\mathcal E$, at most $B$ distinct
tokens cross any edge, so every outgoing walk queue has size at most
$B$ in every step. No token is discarded because of congestion,
and the walks agree. A token contributes at most one message to a
queue in each step, even if it crosses the same edge several times.

\emph{Path records and arbitrary executions.}
Token identifiers $(\ell,v_i,j)$ specify the phase, origin, and trial,
so they are unique within a guess. Each call initializes a fresh
predecessor map, and installed paths store their own pointers.
Communication from one guess finishes before the next begins,
so identifiers can be reused across guesses. When a token first
arrives at a node, its predecessor has a strictly earlier first-arrival
time. Following the immutable predecessor pointers therefore reaches
its red origin along a simple path of at most $L$ edges. The path ends
at the successful blue node and has no internal blue node, since
tokens stop on entering blue nodes. Every edge of this path was
crossed by that token.

Each successful token sends an acknowledgement along this path.
On $\mathcal E$, at most $B$ acknowledgements use any edge, so none
is discarded and all arrive at their origins within $L$ superrounds.
Every edge has at most $B$ installed paths, so the congestion check
passes. This proves (ii).

On any execution, every token or acknowledgement discarded because
of congestion belongs to a queue of size greater than $B$, so its
recorded maximum exceeds $B$. The congestion check fails if this
happens or if an edge has more than $B$ installed paths. Thus, whenever
the check passes, the walks agree with those without congestion
limits and every successful token has a complete installed path.
Each red origin $v$ has exactly $S_v$ installed paths, and both
endpoints of every edge know the same installed path IDs.

\textsc{FinalizePaths} assigns slots from these identical lists and
keeps them fixed until the routine ends. Each removed origin marks its
local path records and sends one keep message along each path. Within
$L$ superrounds, the message marks the local record at every node of
the path and delivers its index and the origin's path count to the
blue endpoint. All other path records remain unmarked and are discarded.
Thus the retained paths are exactly those whose red origins have
$S_v\ge r/16$; their edge congestion is still at most $B$.
If the congestion check fails, every node returns removal bit zero
and no paths are retained. This proves (iii).
The walk, acknowledgement, and finalization stages each use at most $LB$
rounds, and the global check uses $2R$
rounds. With $B=O(\log n)$ and $L=8H$, this proves the time bound.
\end{proof}

\subsection{Progress of the hierarchy}\label{sec:main-progress}

Let $W_\ell=\{v_i:o_i=1\}$ before phase $\ell$, and let $D_\ell$ be
the nodes with $\mathsf{removed}_i=1$ in that phase. Thus $W_0=V$ and
$W_{\ell+1}=W_\ell\setminus D_\ell$. The source always remains in $W_\ell$.
Let $\tau$ be the parameter of~\cite{EGP26} defined in
Appendix~\ref{app:exist}.

\begin{lemma}[Progress]\label{lem:main-shrink}
For every guess $\htau\ge\tau$ and every history preceding phase $\ell$,
\[
 \E[|D_\ell|\mid\text{history}]\ge(|W_\ell|-1)/32.
\]
Consequently, after $\Phi=\lceil32(\alpha+2)\ln n\rceil$ phases,
$\Pr[W_\Phi\ne\{s\}]\le n^{-(\alpha+1)}$.
\end{lemma}
\begin{proof}
Condition on the history before phase $\ell$, so $W_\ell$ is fixed.
If $W_\ell=\{s\}$, no nodes are removed and the bound is immediate.
Otherwise, Lemma~\ref{lem:exist intuit} gives a multiset of simple paths
with distinct endpoints in $W_\ell$ and edge congestion at most $4$, such that
every $v\in W_\ell\setminus\{s\}$ is an endpoint of at least
$r=\lceil k/\htau\rceil$ copies. Their length is at most $4\htau$
and, by simplicity, at most $n-1$, hence at most
$H=4\min\{\htau,n-1\}$.

For the analysis, select exactly $r$ incident path copies at each
$v\in W_\ell\setminus\{s\}$ before colouring. A selected copy
contributes to the comparator when $v$ is red and its other endpoint
is blue: orient it from $v$ and stop at its first blue node.
This happens with probability $1/4$, or $1/2$ when the other endpoint
is $s$. A copy selected at both endpoints contributes at most once,
so the resulting paths form a comparator of value $X$ with
\begin{equation}\label{eq:main-comparator-expectation}
 \E[X]\ge r(|W_\ell|-1)/4.
\end{equation}

For the walks without congestion limits, apply
Lemma~\ref{lem:main-sampling}(i) for each colouring and then average
over the colouring. By~\eqref{eq:main-comparator-expectation},
\[
 \E[S]\ge\E[X]/2\ge r(|W_\ell|-1)/8.
\]
If the congestion check passes, each red origin $v$ has exactly $S_v$
installed paths and is removed exactly when $S_v\ge r/16$.
Since $S_v\le r$, on this event
\[
 S\le r|D_\ell|+r(|W_\ell|-1)/16.
\]
If the check fails, we still have $S\le r(|W_\ell|-1)$.
By Lemma~\ref{lem:main-sampling}(ii), the probability of failure is
at most $\delta_n$ for every colouring. Therefore,
\[
 \E[S]\le r\E[|D_\ell|]+\frac{r(|W_\ell|-1)}{16}
          +r(|W_\ell|-1)\delta_n.
\]
Combining the two bounds on $\E[S]$ and using $\delta_n<1/32$ gives
\[
 \E[|D_\ell|]\ge(1/16-\delta_n)(|W_\ell|-1)
                 \ge(|W_\ell|-1)/32.
\]
This holds for every history. Since $W_{\ell+1}=W_\ell\setminus D_\ell$,
\[
 \E[|W_{\ell+1}|-1\mid\text{history}]
 \le(31/32)(|W_\ell|-1).
\]
Iterating for $\Phi$ phases and applying Markov's inequality gives
\[
 \Pr[W_\Phi\ne\{s\}]\le\E[|W_\Phi|-1]
 \le(31/32)^\Phi(n-1)
 \le n e^{-\Phi/32}\le n^{-(\alpha+1)}.
\]
\end{proof}

\subsection{Correctness and running time}\label{sec:main-proof}

\begin{lemma}[Packet delivery]\label{lem:main-dissemination}
For every guess, if $W_\Phi=\{s\}$, processing the phases in reverse
order as in Algorithm~\ref{alg:main-broadcast} delivers all packets
to every node in $O(\htau\log^2 n)$ rounds.
\end{lemma}
\begin{proof}
Fix a phase $\ell$ and suppose every node of $W_{\ell+1}$ has all
packets. By Lemma~\ref{lem:main-sampling}(iii), each $v\in D_\ell$
has $S_v\ge r/16$ retained paths ending at blue nodes of $W_{\ell+1}$.
The retained paths have length at most $8H$ and edge congestion at
most $B$.

\textsc{FinalizePaths} numbers the paths from each red origin $v$
from $1$ to $S_v$ and gives each blue endpoint its path index $j$
and the count $S_v$. In \textsc{SendPackets}, path $j$ carries the
packets with indices $j,j+S_v,j+2S_v,\ldots\le k$ back to $v$.
These assignments partition $\{1,\ldots,k\}$, and each path carries
at most
\[
 \left\lceil\frac{k}{S_v}\right\rceil
 \le\left\lceil\frac{16k}{r}\right\rceil\le16\htau
\]
packets, since $r\ge k/\htau$ and $\htau$ is an integer.

Each retained path has its own slot on each edge, so it can forward
one packet per edge per superround. Received packets wait for the
next superround. Pipelining along paths of length at most $8H$
therefore delivers all assigned packets within $8H+16\htau$
superrounds. Thus every node of $D_\ell$, and hence of
$W_\ell=W_{\ell+1}\cup D_\ell$, has all packets.

Starting with $W_\Phi=\{s\}$ and applying this argument for
$\ell=\Phi-1,\ldots,0$ proves delivery to all nodes.
Each superround takes $B$ rounds, so the total time is
\[
 \Phi B(8H+16\htau)=O(\htau\log^2 n),
\]
using $H\le4\htau$, $B=O(\log n)$, and $\Phi=O(\log n)$.
\end{proof}

\begin{proof}[Proof of Theorem~\ref{thm:main}]
For $n\ge2$, \textsc{BuildBFS} synchronizes all nodes in $O(R)$ rounds.
We first show that the initial guess is at most $\tau$, while BFS
pipelining gives the upper bound $\tau\le R+k-1$.
In the time-expanded graph of Appendix~\ref{app:exist}, a node at
distance $R$ is unreachable before time $R$, and the cut consisting of
all copies of $s$ has outgoing capacity $T\delta_s$ by time $T$.
Conversely, \textsc{BroadcastBFS} delivers $p_j$ to every non-source
node $v_i$ in round $j+d_i-1$. For each target, the $k$ packet routes
give a flow of value $k$ by time $R+k-1$. Therefore
\begin{equation}\label{eq:main-lower-bounds}
 \max\{R,\lceil k/\delta_s\rceil\}\le\tau\le R+k-1.
\end{equation}
Every guess is at least the initial value on the left, so
\[
 1\le r=\lceil k/\htau\rceil\le\delta_s\le n-1,\qquad
 R\le H=4\min\{\htau,n-1\}\le4n.
\]
Thus every call to \textsc{Optimize} satisfies the assumptions of
Lemma~\ref{lem:main-optimization}.

The congestion check and the hierarchy check each aggregate an OR
up the BFS tree and broadcast the result in $2R$ rounds. They pass
exactly when every $\omega_i\le B$ and when $W_\Phi=\{s\}$,
respectively. Each communication stage has a fixed duration determined
by the common parameters, and both checks give all nodes the same
result. Thus all nodes stay synchronized and take the same branches.
Whenever the hierarchy check passes, Lemma~\ref{lem:main-dissemination}
guarantees packet delivery. The BFS fallback delivers all packets
within $R+k-1$ rounds as shown above.

By Lemmas~\ref{lem:main-optimization} and~\ref{lem:main-sampling},
each phase takes $O(H\log^2 n+R)$ rounds on every execution.
Since $R\le H\le4\htau$ and $\Phi=O(\log n)$, a guess below $R+k$
costs $O(\htau\log^3 n)$ rounds, including the hierarchy check and
any packet delivery.

The algorithm stops by the first guess at least $R+k$, which invokes
the BFS fallback. The initial guess is below $R+k$, and guesses
double, so this first guess is below $2(R+k)$ and the sum of all
earlier guesses is $O(R+k)$. Including initialization and the fallback,
every execution finishes correctly within
\[
 O((R+k)\log^3 n)
 =O((\operatorname{diam}(G)+k)\log^3 n)\quad\text{rounds}.
\]

For the high-probability bound, let $\htau^*$ be the first guess in
the doubling sequence with $\htau^*\ge\tau$. By
\eqref{eq:main-lower-bounds}, the initial guess is at most $\tau$,
so $\htau^*<2\tau$. Conditional on any history reaching $\htau^*$,
the algorithm either invokes the BFS fallback or, by
Lemma~\ref{lem:main-shrink}, passes the hierarchy check with probability
at least $1-n^{-(\alpha+1)}$. Hence it finishes by this guess with
probability at least $1-n^{-\alpha}$. The sum of the guesses up to
$\htau^*$ is less than $2\htau^*$, and $R\le\htau^*$, so the total
time on this event is
\[
 O(\htau^*\log^3 n)=O(\tau\log^3 n)
 =O(\mathrm{OPT}(G,\mathcal I)\log^3 n)
\]
by~\cite[Theorem~1]{EGP26}.

Finally, $k=n^{O(1)}$ by the model, every guess is below
$2(R+k)$, and $r\le n$, $H\le4n$, and $\Phi=O(\log n)$.
Token IDs, packet and path indices, path counts, queue lengths, and
round counters therefore fit in $O(\log n)$ bits. Each message
outside optimization contains only a constant number of these values
and at most one packet, so it also uses $O(\log n)$ bits.
Optimization messages and output values have the same bound by
Appendix~\ref{app:alt} and Lemma~\ref{lem:main-optimization}.
Thus all communication fits CONGEST, completing the proof.
\end{proof}

\section{Existence of short paths}\label{app:exist}

In this section, we derive Lemma~\ref{lem:exist intuit} from the
analysis of~\cite{EGP26}, where the statement appears in the proof
of Theorem~2. We prove the lemma for $\htau=\tau$. For $\htau>\tau$,
the same multiset of paths works: the required number of paths at
each node does not increase, and the allowed path length does not
decrease.

We first formally define $\tau$ as in~\cite{EGP26}. For an integer
$T\ge0$, the \emph{time-expanded graph} $G[T]$ has a node $(v,t)$
for every $v\in V$ and $t\in\{0,\ldots,T\}$. Each edge
$\{u,v\}\in E$ gives arcs $(u,t)\to(v,t+1)$ and
$(v,t)\to(u,t+1)$ of capacity $1$ for every $0\le t<T$.
For each $v\in V$ and $0\le t<T$, an arc $(v,t)\to(v,t+1)$
of infinite capacity represents storing information at $v$.
For $v\ne s$, let $C_T(s,v)$ be the minimum capacity of a cut
separating $(s,0)$ from $(v,T)$ in $G[T]$. Define
\[
  \tau=\min\{T: C_T(s,v)\ge k\text{ for every }v\ne s\}.
\]

We now prove Lemma~\ref{lem:exist intuit} using two lemmas
from~\cite{EGP26}. The second is due to Chuzhoy, Parter, and
Tan~\cite{CPT20}.

\begin{lemma}[{\cite[Lemma~8]{EGP26}}]\label{lem:egp-paths}
Let $T\ge1$ be an integer and $v\ne s$. If $C_T(s,v)\ge k$, then
$G$ contains at least $\lceil k/T\rceil$ edge-disjoint simple paths
from $s$ to $v$, each of length at most $\min\{T,n-1\}$.
\end{lemma}

\begin{lemma}[{\cite[Lemma~9]{EGP26}}]\label{lem:cpt}
Let $r,d\ge1$ be integers and $G'$ a finite undirected multigraph without
self-loops in which every two distinct nodes are joined by $r$
edge-disjoint paths of length at most $d$. Let $s\in V(G')$ and
$U\subseteq V(G')\setminus\{s\}$. There is a multiset $\mathcal P$
of simple paths with distinct endpoints in $U\cup\{s\}$ such that
every node of $U$ is an endpoint of at least $r$ paths, each path has
length at most $2d$, and each edge belongs to at most $2$ paths.
\end{lemma}

\begin{proof}[Proof of Lemma~\ref{lem:exist intuit}]
Fix $W\subseteq V$ containing $s$ and take $\htau=\tau$.
Set $r=\lceil k/\tau\rceil$. By the definition of $\tau$,
$C_\tau(s,v)\ge k$ for every $v\ne s$, so
Lemma~\ref{lem:egp-paths} gives a family $\mathcal R_v$ of $r$
edge-disjoint simple paths from $s$ to $v$, each of length at most
$\tau$.

Replace every edge of $G$ by two parallel copies to obtain $2G$.
We show that every two distinct nodes in $2G$ are joined by $r$
edge-disjoint paths of length at most $2\tau$. Pairs containing $s$
already have such paths. For distinct $u,v\ne s$, pair the paths of
$\mathcal R_u$ with those of $\mathcal R_v$. For each pair, follow
the first path from $u$ to $s$ using the first edge copies, then the
second path from $s$ to $v$ using the second edge copies. These $r$
walks are edge-disjoint because each family is edge-disjoint and
the two families use different edge copies. Each walk has length
at most $2\tau$; removing its cycles gives the required simple paths.

Apply Lemma~\ref{lem:cpt} with $G'=2G$, $d=2\tau$, and
$U=W\setminus\{s\}$. It gives a multiset of simple paths with
distinct endpoints in $W$, such that each node of $W\setminus\{s\}$
is an endpoint of at least $r$ paths. Each path has length at most
$4\tau$, and each edge copy belongs to at most two paths.
Replace each edge copy by its original edge in
$G$, counting paths separately even if they become identical.
The node sequences do not change, so the paths remain simple and
keep their endpoints and lengths. Each original edge has two copies,
so it belongs to at most four paths, as required.
\end{proof}

\section{Convex optimization lemmas}\label{app:convex}

We prove the optimization results used in
Lemma~\ref{lem:main-optimization}. First we bound the error of mirror-prox
with accurate steps, then verify the properties of the regularizer and
show how to compute each step in $O(\log n)$ CONGEST rounds.
All logarithms are natural unless a base is displayed.

\subsection{Setting}\label{app:setting}

Throughout this appendix, $G$ is a connected undirected simple graph with
$n\ge2$ nodes, $\Red$ and $\Blue$ are disjoint sets of nodes, and
$1\le r\le n$ and $1\le H\le4n$ are integers. The nodes know $n,r,H$
and their own colours; neighbours exchange colours in one round.
Each edge gives both directed arcs, except that all arcs leaving blue
nodes are deleted. There is one variable for each remaining arc and one
injection variable for each red node; all other injections are zero.
An arc variable is stored at its tail, and an injection or a potential
is stored at its node. Blue nodes own no variables or potentials.

\paragraph{Notation.} Let $V'=V\setminus\Blue$ and let $\Var$ be the set
of variables, with $m=|\Var|\le n^2$. The upper bound $U_j$ is $4$ for
an arc and $r$ for an injection; write $\Ub=\max\{4,r\}\le4n$.
The matrix $A\in\mathbb R^{V'\times\Var}$ records imbalances: the column
of an arc $(u,v)$ has $+1$ in row $u$ and, if $v\in V'$, $-1$ in row
$v$; the column of $q_v$ has $-1$ in row $v$. All other entries are zero.
Thus $(Ax)_v=\outflow(v)-\inflow(v)-q_v$.
Set $c_e=1/(8H)$ for an arc and $c_{q_v}=-1/2$. The objective and the
associated game are
\[
 F(x)=\|Ax\|_1+c^{\top}x=\max_{y\in[-1,1]^{V'}}L(x,y),
 \qquad L(x,y)=y^{\top}Ax+c^{\top}x.
\]
Every row of $A$ has at most $2n$ nonzero entries and every column at most
$2$. Let $\Inc=\{(v,j):A_{vj}\ne0\}$ be the set of \emph{incidences},
$\lambda_j\in\{1,2\}$ the number of incidences of $j$, and
$\sigma_v(x)=\sum_{j:(v,j)\in\Inc}x_j$. For $a,b>0$, write
$\KL(a\|b)=a\log\frac ab-a+b$.

\paragraph{Domain and regularizer.} Let $\nu=2^{-6}n^{-4}$,
$\Xnu=\prod_j[\nu,U_j]$, $\Pot=[-1,1]^{V'}$, and $\Dom=\Xnu\times\Pot$.
Write $w=(x,y)\in\Dom$. The positive floor $\nu$ keeps logarithms bounded.
We use the regularizer
\[
  \varphi(x,y)=K\sum_{(v,j)\in\Inc}\Bigl(\frac{x_jy_v^2}2+\beta x_j\log\frac{x_j}\nu\Bigr),
  \qquad K=6,\ \beta=16,
\]
and start at $w_0=(\nu,\dots,\nu;0,\dots,0)$. On $\Dom$,
$\varphi\ge0=\varphi(w_0)$. Its \emph{Bregman divergence} is
$B_w(u)=\varphi(u)-\varphi(w)-\langle\nabla\varphi(w),u-w\rangle$. The
\emph{game gradient} is $g(x,y)=(A^{\top}y+c,\,-Ax)$. For $w\in\Dom$ and a
vector $\xi$, an \emph{exact step} from $w$ with $\xi$ minimizes
$\langle\xi,u\rangle+B_w(u)$ over $u\in\Dom$. Equivalently, it
maximizes $h_s(u)=\langle s,u\rangle-\varphi(u)$ over $u\in\Dom$, where
$s=\nabla\varphi(w)-\xi$ is called the \emph{signal}.

\begin{definition}[Accurate steps]\label{def:acc}
A point $\tilde w\in\Dom$ is an \emph{accurate step} from $w$ with $\xi$ if it
is an exact step from $w$ with $\xi+e$ for a vector $e$ with
$|e_j|\le\varepsilon_x:=2^{-9}n^{-3}$ for every variable $j$ and
$|e_v|\le\varepsilon_y:=2^{-12}n^{-1}$ for every potential $v$.
\end{definition}

\subsection{Mirror-prox with accurate steps}\label{app:mp}

The analysis in this subsection applies to any $\varphi$ that is convex on
$\Dom$, differentiable on an open set containing $\Dom$, and satisfies
$\varphi\ge0=\varphi(w_0)$ on $\Dom$.

\begin{definition}[\cite{CST21}]\label{def:rl}
$L$ is \emph{relatively Lipschitz} with respect to $\varphi$ if for all
$w,w',w''\in\Dom$,
$\langle g(w')-g(w),\,w'-w''\rangle\le B_w(w')+B_{w'}(w'')$.
\end{definition}

\paragraph{The method.} Starting from $w_0$, for $t=0,\dots,N-1$, mirror-prox
computes $w_{t+1/2}$ as an accurate step from $w_t$ with $g(w_t)$, and
$w_{t+1}$ as an accurate step from $w_t$ with $g(w_{t+1/2})$. The output
$(\bar x,\bar y)$ is the average of the points $w_{t+1/2}$.

\begin{lemma}[Three-point inequality]\label{lem:three}
If $z$ minimizes $\langle\xi,u\rangle+B_w(u)$ over $u\in\Dom$, then for every
$u\in\Dom$, $\langle\xi,z-u\rangle\le B_w(u)-B_z(u)-B_w(z)$.
\end{lemma}
\begin{proof}
The function $u\mapsto\langle\xi,u\rangle+B_w(u)$ has gradient
$\xi+\nabla\varphi(u)-\nabla\varphi(w)$. Since $z$ minimizes it over the convex
set $\Dom$, $\langle\xi+\nabla\varphi(z)-\nabla\varphi(w),u-z\rangle\ge0$.
Expanding the definitions gives
$\langle\nabla\varphi(z)-\nabla\varphi(w),u-z\rangle=B_w(u)-B_z(u)-B_w(z)$.
\end{proof}

\begin{lemma}[Mirror-prox regret]\label{lem:mperr}
Let $L$ be relatively Lipschitz with respect to $\varphi$. Let $w_{t+1/2}$ be
the minimizer of $\langle g(w_t)+e_t,u\rangle+B_{w_t}(u)$ and $w_{t+1}$ the
minimizer of $\langle g(w_{t+1/2})+e'_t,u\rangle+B_{w_t}(u)$ over $\Dom$. Then
for every $u\in\Dom$,
\[
  \sum_{t<N}\langle g(w_{t+1/2}),w_{t+1/2}-u\rangle\;\le\;B_{w_0}(u)+\sum_{t<N}E_t,
  \qquad E_t=\langle e'_t,u-w_{t+1}\rangle+\langle e_t,w_{t+1}-w_{t+1/2}\rangle .
\]
\end{lemma}
\noindent With $e_t=e'_t=0$, this is the guarantee of mirror-prox in the form
of~\cite{CST21}.
\begin{proof}
Fix $t$ and write $w=w_t$, $w'=w_{t+1/2}$, $w''=w_{t+1}$.
Lemma~\ref{lem:three} for $w''$ (vector $g(w')+e'_t$, point $u$) and for $w'$
(vector $g(w)+e_t$, point $w''$) gives
\begin{align*}
  \langle g(w'),w''-u\rangle&\le B_w(u)-B_{w''}(u)-B_w(w'')+\langle e'_t,u-w''\rangle,\\
  \langle g(w),w'-w''\rangle&\le B_w(w'')-B_{w'}(w'')-B_w(w')+\langle e_t,w''-w'\rangle.
\end{align*}
Since
$\langle g(w'),w'-u\rangle=\langle g(w'),w''-u\rangle+\langle g(w),w'-w''\rangle+\langle g(w')-g(w),w'-w''\rangle$,
adding the two inequalities and Definition~\ref{def:rl} yields
$\langle g(w'),w'-u\rangle\le B_w(u)-B_{w''}(u)+E_t$. Summing over $t$, the
terms $B_{w_t}(u)-B_{w_{t+1}}(u)$ telescope, and $B_{w_N}(u)\ge0$.
\end{proof}

\begin{theorem}[Mirror-prox with accurate steps]\label{thm:mp-formal}
Suppose that $\varphi$ is convex on $\Dom$ and differentiable on an open set
containing $\Dom$, that $\varphi\ge0=\varphi(w_0)$ on $\Dom$, and that
$L$ is relatively Lipschitz with respect to $\varphi$.
For every integer $N\ge1$, mirror-prox with accurate steps returns an average
$(\bar x,\bar y)\in\Dom$ such that, for every
$x'\in\Xnu$ and $y'\in\Pot$,
\[
  L(\bar x,y')-L(x',\bar y)
  \le\frac{\varphi(x',y')}{N}+0.02.
\]
In particular, $F(\bar x)-F(x')$ is bounded by the right-hand side
with $y'_v=\sign((A\bar x)_v)$, taking $\sign(0)=0$.
\end{theorem}
\begin{proof}
For $w=(x,y)$ and $u=(x',y')\in\Dom$,
$\langle g(w),w-u\rangle=\langle A^{\top}y+c,x-x'\rangle-\langle Ax,y-y'\rangle
=L(x,y')-L(x',y)$. Since $L$ is affine in each argument, the average of these
over the points $w_{t+1/2}$ is $L(\bar x,y')-L(x',\bar y)$. So it suffices to
divide Lemma~\ref{lem:mperr} by $N$ and to bound $B_{w_0}(u)$ and $|E_t|$.
Since $w_0$ minimizes $\varphi$ over $\Dom$,
$\langle\nabla\varphi(w_0),u-w_0\rangle\ge0$, so
$B_{w_0}(u)\le\varphi(u)-\varphi(w_0)=\varphi(u)$. For $a,b\in\Dom$,
$|\langle e,a-b\rangle|\le\varepsilon_x\sum_jU_j+2\varepsilon_y|V'|\le4n^3\varepsilon_x+2n\varepsilon_y$,
since $\sum_jU_j\le m\Ub\le4n^3$. Hence
$|E_t|\le8n^3\varepsilon_x+4n\varepsilon_y=2^{-6}+2^{-10}\le0.02$.
For the final assertion, $F(\bar x)=L(\bar x,y')$ for the stated
$y'$, while $L(x',\bar y)\le F(x')$.
\end{proof}

\subsection{Sherman's regularizer}\label{app:reg}

We now verify convexity, relative Lipschitzness, and the comparator bound
for the regularizer defined in Subsection~\ref{app:setting}.
For $\xi>0$ and $\eta\in\mathbb R$ let
$\psi(\xi,\eta)=\frac{\xi\eta^2}2+\beta\xi\log\frac\xi\nu$, so that
$\varphi(x,y)=K\sum_{(v,j)\in\Inc}\psi(x_j,y_v)$. For two points
$(\xi,\eta),(\xi',\eta')$ write $\Delta\xi=\xi'-\xi$, $\Delta\eta=\eta'-\eta$.

\begin{lemma}[Bregman divergence of $\psi$]\label{lem:bpsi}
$B^{\psi}_{(\xi,\eta)}(\xi',\eta')=\beta\,\KL(\xi'\|\xi)+\frac{\xi'}2\Delta\eta^2+\eta\,\Delta\eta\,\Delta\xi$.
\end{lemma}
\begin{proof}
The entropy term contributes $\beta\KL(\xi'\|\xi)$. The quadratic term
contributes
\[
 \frac{\xi'\eta'^2}2-\frac{\xi\eta^2}2
 -\frac{\eta^2}2\Delta\xi-\xi\eta\Delta\eta
 =\frac{\xi'}2\Delta\eta^2+\eta\Delta\eta\Delta\xi.
\]
\end{proof}

\begin{lemma}[Bounds on $\KL$]\label{lem:kl}
For $a,b>0$:
(i) $\KL(a\|b)\ge\frac{(a-b)^2}{2\max\{a,b\}}$;
(ii) if $a\le b/4$, then $\KL(a\|b)\ge\frac25 b$;
(iii) if $a\ge e^2b$, then $\KL(a\|b)\ge a-b$.
\end{lemma}
\begin{proof}
(i) As a function of $a$, $\KL(a\|b)$ vanishes together with its derivative
$\log(a/b)$ at $a=b$, and its second derivative $1/a$ is at least
$1/\max\{a,b\}$ between $a$ and $b$.
(ii) The function decreases for $a<b$, so if $a\le b/4$, then
$\KL(a\|b)\ge\KL(b/4\|b)=b(3/4-\log4/4)>2b/5$.
(iii) If $a\ge e^2b$, then $\log(a/b)\ge2$, giving
$\KL(a\|b)\ge2a-a+b\ge a-b$.
\end{proof}

\begin{lemma}[Convexity]\label{lem:lower}
For $(\xi,\eta),(\xi',\eta')\in(0,\infty)\times[-1,1]$,
\[
 B^{\psi}_{(\xi,\eta)}(\xi',\eta')
 \ge\frac\beta2\KL(\xi'\|\xi)+\frac{\xi'}4(\eta'-\eta)^2.
\]
In particular, $\psi$ is convex on $(0,\infty)\times[-1,1]$, and
$\varphi$ is convex on $\Dom$.
\end{lemma}
\begin{proof}
By Lemma~\ref{lem:bpsi} and $|\eta|\le1$, it suffices to show
$|\Delta\xi\Delta\eta|\le\frac\beta2\KL(\xi'\|\xi)+\frac{\xi'}4\Delta\eta^2$.
If $\xi'\ge\xi/4$, then $\max\{\xi,\xi'\}\le4\xi'$, so by
Lemma~\ref{lem:kl}(i)
$\frac\beta2\KL(\xi'\|\xi)\ge\frac{\beta\Delta\xi^2}{16\xi'}=\frac{\Delta\xi^2}{\xi'}$,
and $\frac{\Delta\xi^2}{\xi'}+\frac{\xi'}4\Delta\eta^2\ge|\Delta\xi\Delta\eta|$.
If $\xi'<\xi/4$, then by Lemma~\ref{lem:kl}(ii)
$\frac\beta2\KL(\xi'\|\xi)\ge\frac{16}5\xi\ge2|\Delta\xi|\ge|\Delta\xi\Delta\eta|$.
A differentiable function whose Bregman divergence is nonnegative on a convex
set is convex there, and $\varphi$ is a nonnegative combination of copies of
$\psi$.
\end{proof}

\begin{lemma}[Three points in the plane]\label{lem:pair}
For three points $(\xi,\eta),(\xi',\eta'),(\xi'',\eta'')$
in $(0,\infty)\times[-1,1]$, let
\[
 P=\beta\KL(\xi'\|\xi)+\tfrac{\xi'}2(\eta'-\eta)^2,
 \qquad Q=\beta\KL(\xi''\|\xi')+\tfrac{\xi''}2(\eta''-\eta')^2.
\]
Then
\[
 |\xi'-\xi|\,|\eta'-\eta''|+|\eta'-\eta|\,|\xi'-\xi''|
 \le3(P+Q).
\]
\end{lemma}
\begin{proof}
Write $T_1,T_2$ for the two terms on the left. We use
$|\eta'-\eta|,|\eta'-\eta''|\le2$ and
$ab\le\gamma a^2/2+b^2/(2\gamma)$ for $\gamma>0$.

\emph{Bound on $T_2$.} We show $T_2\le P+\frac8\beta Q$.
\begin{itemize}[nosep]
  \item If $\xi''\le e^2\xi'$: $\max\{\xi',\xi''\}\le e^2\xi'$, so
        $\KL(\xi''\|\xi')\ge\frac{(\xi'-\xi'')^2}{2e^2\xi'}$ and
        $T_2\le\frac{\xi'}2(\eta'-\eta)^2+\frac{(\xi'-\xi'')^2}{2\xi'}\le P+\frac{e^2}\beta Q$.
  \item If $\xi''>e^2\xi'$:
        $T_2\le2(\xi''-\xi')\le2\KL(\xi''\|\xi')\le\frac2\beta Q$.
\end{itemize}
\emph{Bound on $T_1$.} We show $T_1\le Q+\frac{16}\beta P+\frac{20}\beta Q$.
\begin{itemize}[nosep]
  \item If $\xi>4\xi'$: $|\xi'-\xi|\le\xi$ and $\KL(\xi'\|\xi)\ge\frac25\xi$,
        so $T_1\le2\xi\le5\KL(\xi'\|\xi)\le\frac5\beta P$.
  \item If $\xi\le4\xi'$ and $\xi''\ge\xi'/4$: $\max\{\xi,\xi'\}\le4\xi'\le16\xi''$,
        so $\KL(\xi'\|\xi)\ge\frac{(\xi'-\xi)^2}{32\xi''}$ and
        $T_1\le\frac{\xi''}2(\eta'-\eta'')^2+\frac{(\xi'-\xi)^2}{2\xi''}\le Q+\frac{16}\beta P$.
  \item If $\xi\le4\xi'$ and $\xi''<\xi'/4$: $|\xi'-\xi|\le4\xi'$ and
        $\KL(\xi''\|\xi')\ge\frac25\xi'$, so
        $T_1\le8\xi'\le20\KL(\xi''\|\xi')\le\frac{20}\beta Q$.
\end{itemize}
Adding, $T_1+T_2\le(1+\frac{16}\beta)P+(1+\frac{28}\beta)Q\le3(P+Q)$ for
$\beta=16$.
\end{proof}

\begin{lemma}[Relative Lipschitzness]\label{lem:sherman-formal}
For the regularizer $\varphi$ of Subsection~\ref{app:setting}, with
$K=6$ and $\beta=16$, $\varphi$ is convex on $\Dom$ and $L$ is
relatively Lipschitz with respect to $\varphi$:
\[
  \langle g(w')-g(w),w'-w''\rangle
  \le B_w(w')+B_{w'}(w'')\qquad(w,w',w''\in\Dom).
\]
\end{lemma}
\begin{proof}
Convexity follows from Lemma~\ref{lem:lower}.
Let $w,w',w''\in\Dom$. The vector $c$ cancels in
$g(w')-g(w)=(A^{\top}(y'-y),-A(x'-x))$, so
\[
  \langle g(w')-g(w),w'-w''\rangle
  =\sum_{(v,j)\in\Inc}A_{vj}\bigl[(y'_v-y_v)(x'_j-x''_j)-(x'_j-x_j)(y'_v-y''_v)\bigr].
\]
For each incidence $(v,j)$, apply Lemma~\ref{lem:pair} to the points
$(x_j,y_v),(x'_j,y'_v),(x''_j,y''_v)$: the bracket is at most $3(P+Q)$ in
absolute value. By Lemma~\ref{lem:lower},
$P\le2B^{\psi}_{(x_j,y_v)}(x'_j,y'_v)$ and
$Q\le2B^{\psi}_{(x'_j,y'_v)}(x''_j,y''_v)$. Since
$B_w(w')=K\sum_{(v,j)\in\Inc}B^{\psi}_{(x_j,y_v)}(x'_j,y'_v)$ and
$|A_{vj}|=1$ on $\Inc$, the sum is at
most $\frac6K\bigl(B_w(w')+B_{w'}(w'')\bigr)=B_w(w')+B_{w'}(w'')$.
\end{proof}

\begin{lemma}[Cost of a floored comparator]\label{lem:phistar-formal}
Let $x^*\in\prod_{j\in\Var}[0,U_j]$ be integral and put
$x^\nu_j=\max\{x^*_j,\nu\}$. Then $x^\nu\in\Xnu$ and, for every
$y'\in\Pot$,
\[
  \varphi(x^\nu,y')\le2505\|x^*\|_1\ln n+\frac1{32},
  \qquad F(x^\nu)\le F(x^*)+\frac3{256}.
\]
In particular, if $\|x^*\|_1\le(H+1)X$ for some $X\ge1$, then
$\varphi(x^\nu,y')=O(HX\log n)$.
\end{lemma}
\begin{proof}
Since $\nu\le x^\nu_j\le U_j$ for every $j$, $x^\nu\in\Xnu$. Also,
\[
 \log(\Ub/\nu)\le\log(256n^5)\le13\ln n.
\]
In $\varphi(x^\nu,y')$, a variable
with $x^*_j=0$ contributes at most $K\lambda_j\nu/2\le6\nu$, in total at most
$6m\nu\le\frac1{32}$. A variable with $x^*_j\ge1$ contributes at most
\[
 K\lambda_jx^*_j\Bigl(\frac12+\beta\log\frac{\Ub}\nu\Bigr)
 \le x^*_j(6+2496\ln n)\le2505\,x^*_j\ln n.
\]
Summing proves the regularizer bound and its stated consequence.
For $F$: $\|A(x^\nu-x^*)\|_1\le2m\nu$ and
$c^{\top}(x^\nu-x^*)\le m\nu$, so
$F(x^\nu)\le F(x^*)+3m\nu\le F(x^*)+\frac3{256}$.
\end{proof}

\subsection{Local steps by alternation}\label{app:alt}

Consider a step from $w$ with $\xi=g(w')$ for $w,w'\in\Dom$ (in mirror-prox,
$w'$ is $w_t$ or $w_{t+1/2}$). Each entry of $\nabla\varphi(w)$ and of $g(w')$
depends only on coordinates stored at its node and its neighbours.
Using the grids below, nodes exchange the needed coordinates in $O(1)$
rounds and compute their entries of $s=\nabla\varphi(w)-\xi$ locally.
The signal itself need not be transmitted.

Write a signal as $s=(s^x,s^y)$, with $s^x$ the entries for the variables and
$s^y$ those for the potentials. For every $v\in V'$, we have
$\sigma_v(x)\ge\nu>0$: the connected graph has $n\ge2$ nodes, so every
non-blue node is the tail of an arc. To maximize $h_s$, we alternate
between optimizing $x$ with $y$ fixed and optimizing $y$ with $x$ fixed.
These \emph{block responses} are
\begin{align*}
  X_j(y;s^x)&=\clip_{[\nu,U_j]}\Bigl(\nu\exp\Bigl(\frac{s^x_j-\frac K2\sum_{v:(v,j)\in\Inc}y_v^2}{K\beta\lambda_j}-1\Bigr)\Bigr),\\
  Y_v(x;s^y)&=\clip_{[-1,1]}\Bigl(\frac{s^y_v}{K\,\sigma_v(x)}\Bigr).
\end{align*}
Here $\clip_{[a,b]}(z)=\min\{b,\max\{a,z\}\}$.
$X_j$ uses the potentials incident to $j$; $Y_v$ uses the variables
incident to $v$, including the values of incoming arcs.

\begin{lemma}[Block responses]\label{lem:blocks}
(a) For fixed $y$, $X(y;s^x)$ maximizes $h_s(\cdot,y)$ over $\Xnu$.
(b) For fixed $x$, $Y(x;s^y)$ maximizes $h_s(x,\cdot)$ over $\Pot$.
(c) If $\hat x=X(\hat y;s^x)$ and $\hat y=Y(\hat x;s^y)$, then $(\hat x,\hat y)$
maximizes $h_s$ over $\Dom$.
\end{lemma}
\begin{proof}
(a) For fixed $y$, $h_s$ is a sum over $j$ of strictly concave functions of
$x_j$ alone. Setting the derivative to zero gives the unclipped maximizer, and
a strictly concave function of one variable is maximized over an interval at
the clipped point. (b) Up to terms independent of $y$,
$h_s(x,y)=\sum_v(s^y_vy_v-\frac K2\sigma_v(x)y_v^2)$, so the same argument
gives $Y$.
(c) The two block optimality conditions give
\[
 \langle\nabla_xh_s(\hat x,\hat y),x-\hat x\rangle
 +\langle\nabla_yh_s(\hat x,\hat y),y-\hat y\rangle\le0
 \qquad((x,y)\in\Dom).
\]
Since $h_s$ is concave by Lemma~\ref{lem:lower}, this proves global
optimality.
\end{proof}

\begin{lemma}[Contraction]\label{lem:contr}
Fix a signal $s$ and omit it from $X,Y$. For all $y,y'\in\Pot$ and
$x,x'\in\Xnu$:
(a) $|\log X_j(y)-\log X_j(y')|\le\|y-y'\|_\infty/\beta$ for every $j$;
(b) $\|Y(x)-Y(x')\|_\infty\le\|\log x-\log x'\|_\infty$,
where logarithms are taken coordinatewise.
Consequently $T(y)=Y(X(y))$ satisfies $\|T(y)-T(y')\|_\infty\le\|y-y'\|_\infty/16$.
\end{lemma}
\begin{proof}
(a) Clipping is nonexpansive in logarithmic coordinates, and
$|y_v^2-y'^2_v|\le2\|y-y'\|_\infty$, so the exponent changes by at most
$\frac K2\lambda_j\cdot2\|y-y'\|_\infty/(K\beta\lambda_j)$.
(b) The ratio $\sigma_v(x')/\sigma_v(x)$ is a weighted average of the
ratios $x'_j/x_j$ over variables incident to $v$. Thus
$|\log\sigma_v(x')-\log\sigma_v(x)|\le\|\log x'-\log x\|_\infty$.
The map $t\mapsto\clip_{[-1,1]}(s^y_ve^{-t}/K)$ is $1$-Lipschitz: it is constant
where it is clipped, and elsewhere its derivative has absolute value
$|s^y_ve^{-t}/K|\le1$. Apply it at $\log\sigma_v(x)$ and
$\log\sigma_v(x')$.
\end{proof}

\paragraph{Grids and their encoding.} Let $\rho=2^{-18}n^{-3}$.
The \emph{potential grid} is
$\{-1+i\rho:i=0,\ldots,2/\rho\}$.
Since $2/\rho=2^{19}n^3$ is an even integer, this grid contains
$-1,0,1$. Rounding to its
nearest point, with a fixed rule for ties, changes a potential by at most
$\rho$. The \emph{grid of variable $j$} is
\[
  \{\nu(1+\rho)^i:i\ge0,\ \nu(1+\rho)^i<U_j\}\cup\{U_j\}.
\]
It contains $\nu$ and $U_j$, and successive logarithms differ by at most
$\log(1+\rho)\le\rho$. We round variables to a grid point whose logarithm
differs from the input logarithm by at most $\rho$, fixing both endpoints.
Write $\operatorname{rd}$ for these roundings. There are
$O(\rho^{-1}\log(\Ub/\nu))=n^{O(1)}$ variable grid points and
$O(\rho^{-1})=n^{O(1)}$ potential grid points. Every point is rational and
is encoded by its index, including a distinguished index for $U_j$.
Its exact value is recoverable from that index and the known $n,r$.
Thus messages contain $O(\log n)$ bits even if a decoded rational value
requires more bits locally; local computation and memory are unrestricted.

The rounded $X$-response can be computed with finite precision without
testing exact equalities between transcendental values. Approximate its
unclipped logarithm, $\log\nu$ and $\log U_j$ to absolute error at most
$\rho/8$, obtaining $\ell,a,b$, respectively. Output $\nu$ if
$\ell\le a+\rho/2$, and $U_j$ if $\ell\ge b-\rho/2$.
Otherwise approximate the grid-point logarithms to accuracy $\rho/16$
and choose the point whose approximate logarithm is closest to $\ell$.
Its true logarithm is within $\rho/2+2(\rho/16)=5\rho/8$ of $\ell$,
because the logarithmic gaps are at most $\rho$. This rule preserves
exactly any response clipped at an endpoint and changes the logarithm
of an interior response by at most $3\rho/4<\rho$, including the
endpoint cases. All logarithms involved are computable from the
rational grid coordinates. The $Y$-response is rational and is rounded
by rational arithmetic. These evaluation errors are therefore already
included in the stated rounding bounds.

\begin{lemma}[Accurate local steps with finite encodings]\label{lem:alt-formal}
Let $w,w'\in\Dom$ have coordinates on the grids above, stored at their
owners. For the regularizer of Subsection~\ref{app:setting}, the
nodes deterministically compute an accurate step from $w$ with
$\xi=g(w')$ in $O(\log n)$ CONGEST rounds. The output coordinates lie
on the same grids, and each communicated coordinate is represented by
an $O(\log n)$-bit grid index. In particular, the lemma applies to every
step of mirror-prox initialized at $w_0$.
\end{lemma}

\paragraph{The procedure.} Set $\Gamma=\lceil\log_2n\rceil+6$ and
$y^{(0)}=0$. For $i=1,\ldots,\Gamma$, compute
\[
 x^{(i)}=\operatorname{rd}(X(y^{(i-1)};s^x)),
 \qquad y^{(i)}=\operatorname{rd}(Y(x^{(i)};s^y)).
\]
Return $\tilde w=(x^{(\Gamma)},y^{(\Gamma)})$.
Computing $X$ needs the potentials of the neighbours and computing $Y$ needs
the arc values of the arcs entering the node, so each of the $\Gamma=O(\log n)$
repetitions takes $2$ rounds, with one grid point per message.

\begin{proof}[Proof of Lemma~\ref{lem:alt-formal}]
The procedure takes $O(1)+2\Gamma=O(\log n)$ rounds. For accuracy, it suffices
to find a signal $\hat s$ with $\|\hat s^x-s^x\|_\infty\le\varepsilon_x$ and
$\|\hat s^y-s^y\|_\infty\le\varepsilon_y$ such that $\tilde w$ maximizes
$h_{\hat s}$: then $\tilde w$ is the exact step from $w$ with $\xi+e$, where
$e=s-\hat s$.

By Lemma~\ref{lem:contr}(b) and the rounding bounds, each rounded
repetition differs from $T(y)=Y(X(y))$ by at most $2\rho$ in the
$\ell_\infty$ norm. Hence, with
$d_i=\|y^{(i)}-y^{(i-1)}\|_\infty$, we have $d_1\le2$ and
$d_{i+1}\le d_i/16+4\rho$, so $d_\Gamma\le2\cdot16^{1-\Gamma}+5\rho$.

Write $\tilde x=x^{(\Gamma)}$, $\tilde y=y^{(\Gamma)}$,
$x^\circ=X(y^{(\Gamma-1)};s^x)$ and $\hat y=Y(\tilde x;s^y)$, so
$\tilde x=\operatorname{rd}(x^\circ)$ and $\tilde y=\operatorname{rd}(\hat y)$. Define
\begin{align*}
  \hat s^x_j&=s^x_j+K\beta\lambda_j\bigl(\log\tilde x_j-\log x^\circ_j\bigr)
            +\tfrac K2\textstyle\sum_{v:(v,j)\in\Inc}\bigl(\tilde y_v^2-(y^{(\Gamma-1)}_v)^2\bigr),\\
  \hat s^y_v&=s^y_v+K\sigma_v(\tilde x)\,(\tilde y_v-\hat y_v).
\end{align*}
\emph{$\tilde x=X(\tilde y;\hat s^x)$.} By construction, the exponent in
$X_j(\tilde y;\hat s^x)$ equals the exponent in $X_j(y^{(\Gamma-1)};s^x)$ plus
$\log\tilde x_j-\log x^\circ_j$. If $x^\circ_j$ is not clipped, this exponent
is $\log(\tilde x_j/\nu)$, so the result is $\tilde x_j\in[\nu,U_j]$. If
$x^\circ_j$ is clipped, then $x^\circ_j\in\{\nu,U_j\}$ is a grid point,
$\tilde x_j=x^\circ_j$, the exponent is unchanged, and the result is again
$\tilde x_j$.

\emph{$\tilde y=Y(\tilde x;\hat s^y)$.} If $\hat y_v$ is not clipped,
$\hat s^y_v/(K\sigma_v(\tilde x))=\tilde y_v\in[-1,1]$. If it is clipped,
$\hat y_v=\pm1$ is a grid point, $\tilde y_v=\hat y_v$ and $\hat s^y_v=s^y_v$.

By Lemma~\ref{lem:blocks}(c), $\tilde w$ maximizes $h_{\hat s}$. For the
bounds: $|\log\tilde x_j-\log x^\circ_j|\le\rho$, $\lambda_j\le2$ and
$|\tilde y_v^2-(y^{(\Gamma-1)}_v)^2|\le2d_\Gamma$ give
\[
  |\hat s^x_j-s^x_j|\le2K\beta\rho+2Kd_\Gamma\le252\rho+24\cdot16^{1-\Gamma}
  \le2^{-10}n^{-3}+2^{-15}n^{-3}\le\varepsilon_x,
\]
using $16^{\Gamma-1}\ge16^5n^4\ge2^{20}n^3$. Finally
$\sigma_v(\tilde x)\le2n\Ub\le8n^2$ and $|\tilde y_v-\hat y_v|\le\rho$, so
$|\hat s^y_v-s^y_v|\le48n^2\rho\le\varepsilon_y$.
\end{proof}

\end{document}